\documentclass[review,10pt,authoryear]{elsarticle}
\usepackage{natbib}
\setcitestyle{numbers,square}

\usepackage{bm}
\usepackage{amssymb}
\usepackage{amsmath}

\usepackage{color}
\usepackage{geometry}
\begin{document}

\begin{frontmatter}



\title{Robust subband adaptive filters: A Review} 

\author{  Haiquan Zhao$^{a,*}$, Jianhong Ye$^{a}$, Shaohui Lv$^{a}$, and Wenjing Xu$^{a}$}
\affiliation[label2]{organization={Key Laboratory of Magnetic Suspension Technology and Maglev Vehicle, Ministry of Education, School of Electrical Engineering, Southwest Jiaotong University},
	city={Chengdu},
	postcode={610031},
	country={China}}


\nonumnote{This work was supported by the National Natural Science Foundation
	of China (NSF) under Grant 62671522, Grant 62171388, Grant 61871461, and Grant
	61571374.\\ (* Corresponding author).\\Email addresses:  hqzhao\_swjtu@126.com (H. Zhao), yjh\_zcl@163.com (J. Ye), shaohuilv\_swjtu@126.com (S. Lv), wenjingxv@126.com (W. Xu)
}

\begin{abstract}
	Due to its outstanding decorrelation ability, the normalized subband adaptive filter (NSAF) algorithm has been widely used in scenarios involving highly correlated input signals. Under Gaussian noise, the NSAF algorithm based on the mean square error (MSE) criterion has attracted extensive attention due to its low computational complexity and excellent performance for correlated signals. However, practical environments often contain impulsive noise instead of ideal Gaussian noise. Since the MSE criterion is sensitive to outliers, impulsive noise will seriously deteriorate the convergence and steady-state performance of the NSAF algorithm. To suppress impulsive interference, robust subband adaptive filter (RSAF) algorithms usually adopt nonlinear saturation-based loss functions (e.g., $L_p$-norm, Huber function, correntropy) to weaken the impact of outliers. Beyond this core anti-impulsive capability, techniques derived from the RSAF framework for fixed step-size implementation, sparse system identification, nonlinear tasks, censored regression (CR) models, errors-in-variables (EIV) models, and distributed network problems have also attracted considerable scholarly interest. Overall, despite the rapid development of RSAF algorithms in recent years, there remains a lack of comprehensive reviews that systematically summarize their design principles, performance characteristics, and application scopes. Addressing this research gap, this paper presents a systematic overview of RSAF algorithms and proposes several promising future research directions.
\end{abstract}


\end{frontmatter}



\section{Introduction}
For half a century, adaptive filters have been widely applied in acoustics, communications, power systems, speech enhancement, and finance \cite{sayed2003fundamentals,karimi2002nonlinear,ye2024adaptive,lai2013adaptive, diniz2022online, poulo2008adaptive,zhao2013identification,zhao2011low,zhao2014memory,zhao2022robusta,zhao2022robustb,zhao2008novel,peng2026fast}. As is well known, the most prevalent adaptive filtering algorithms are the least mean square (LMS) \cite{widrow1988adaptive} and recursive least squares (RLS) algorithms \cite{diniz1997adaptive,haykin2002adaptive,peng2026fast}, which are rooted in the minimum mean square error (MMSE) and least squares (LS) criteria, respectively. The LMS algorithm features a simple structure and ease of implementation, allowing for optimal estimation under Gaussian noise conditions. However, it suffers from two critical limitations: a slow convergence rate and high sensitivity to input signal power. The Normalized LMS (NLMS) algorithm \cite{slock1993convergence} addresses the latter issue by normalizing the step-size with input signal power, yet its performance remains unsatisfactory when processing colored inputs. In contrast, the RLS algorithm achieves superior convergence performance compared to NLMS, but its computational complexity scales significantly with filter tap length, making it poorly suited for scenarios with limited computational resources (e.g., real-time hearing aid systems in portable devices). 

In practical applications, the input signals of the filter are often exhibit highly correlated. Typical examples include speech signals in acoustic echo cancellation (AEC) and real-world wind speed signals in time-series prediction tasks \cite{mandic2009complex}. To achieve fast convergence under correlated inputs, a variety of decorrelation techniques have been developed, including prewhitening methods \cite{rupp2002family, zhang2016robust}, transform domain filtering \cite{zhao2008stability}, the affine projection algorithm (APA) \cite{ozeki1984adaptive, de2009stochastic}, and subband adaptive filtering (SAF) \cite{lee2004improving, lee2006inherent, yin2010stochastic, 11293772}. The prewhitening methods employ a short decorrelation filter to process input and output signals, improving convergence rate but at the cost of noise amplification and elevated estimation error \cite{rupp2002family}. The transform domain filtering leverages the decorrelation capability of orthogonal transforms (e.g., discrete cosine transform, discrete Fourier transform, and discrete Hartley transform) to accelerate convergence, yet its effectiveness is constrained by fixed transform forms \cite{zhao2008stability}. The APA, proposed by Ozeki et al. based on orthogonal affine projection principles, updates filter weights using historical input data and accelerates the convergence rate of the algorithm for correlated inputs \cite{ozeki1984adaptive}. However, its computational complexity scales as $O(P^3)$ (where $P$ denotes the projection order), remaining relatively high for resource-constrained applications. In contrast, the SAF not only reduces computational complexity but also achieves fast convergence under correlated inputs through down-sampling updates and subband decomposition \cite{de1996acoustic, gilloire2002adaptive, yu2017performance, lee2006mean}. In the classical SAF framework \cite{gilloire2002adaptive}, the adaptive filter’s input and desired signals are decomposed into nearly mutually exclusive subband signals, each processed by an independent adaptive subfilter. However, the classical SAF structure is plagued by aliasing and band-edge effects, which distort subband signals and degrade overall estimation accuracy. To resolve these issues, Lee and Gan proposed the normalized SAF (NSAF) algorithm \cite{lee2004improving}. Unlike the classical SAF, the NSAF algorithm explicitly updates the weight vector of a full-band filter. The constrained optimization problem and weight update equation of the NSAF algorithm are given by:
\begin{equation}
	\begin{split}
		\begin{array}{rcl}
			\begin{aligned}
				\label{001}
				&\text{min}\;\;\lvert\lvert \bm{w}(k+1)-\bm{w}(k)\lvert\lvert_2^2,\;\;\;	\text{s.t.}\;\; e_{i,p,D}(k)=0,i=0,1,2,...,N-1,
			\end{aligned}
		\end{array}
	\end{split}
\end{equation}
\begin{equation}
	\begin{split}
		\begin{array}{rcl}
			\begin{aligned}
				\label{002}
				{\bm w}(k+1)={\bm w}(k)+\mu\sum_{i=0}^{N-1}\frac{\bm{u}_{i}(k) e_{i,D}(k) }{\lvert\lvert \bm{u}_{i}(k)\lvert\lvert_2^2},
			\end{aligned}
		\end{array}
	\end{split}
\end{equation}
respectively. Note that $e_{i,p,D}(k)=d_{i,D}(k)-\bm{u}_{i}^{\text T}(k)\bm{w}(k+1)$ and $e_{i,D}(k)=d_{i,D}(k)-\bm{u}_{i}^{\text T}(k)\bm{w}(k)$ denote the a posteriori and a priori subband estimation errors, respectively. $\bm{w}(k)$ is the filter weight vector, $\bm{u}_i(k)$ and $e_{i,D}(k)$ represent the subband input vector and subband error signal, respectively, $\mu$ is the step-size, and $N$ is the number of subbands.

The evolution of subband adaptive filtering algorithms has progressed along four interconnected research directions. Firstly, to address the inherent trade-off between convergence rate and estimation accuracy caused by the fixed step-size of the NSAF algorithm, various variable step-size (VSS) \cite{zheng2017robust, paleologu2008variable, ni2009variable, shin2012normalised, jeong2012variable, yu2016new,xia2016shrinkage, yu2016band,xu2023robust}, convex combination (CC) \cite{peng2022combined}, and combined step-size (CSS) \cite{shen2017normalized, feng2024multi} strategies have been extensively investigated. These strategies aim to simultaneously enhance the algorithm's performance in terms of convergence rate and steady-state misadjustment. Secondly, efforts to improve algorithm performance in sparse system identification have facilitated the development of specialized NSAF variants \cite{yu2016sparse, heydari2022improved}, which are tailored to exploit the sparsity of target systems for better estimation accuracy. Thirdly, subband filtering algorithms have been extended to diverse application scenarios, including speech enhancement \cite{djendi2013new, bendoumia2021new, djendi2016improved,sayoud2019new,djendi2014new,bendoumia2014variable, ye2024adaptive}, nonlinear system identification \cite{zhao2023flann,yu2022frequency, zhao2023volterra,qian2024robust, guan2023spline,bhattacharjee2022nonlinear, 9005185,6033473, zhang2019subband, zhang2023design, ye2024optimal, wen2021normalized}, distributed networks \cite{huang2021diffusion, shams2017family}, and complex-valued signal processing scenarios \cite{ wen2019augmented, eng2009subband, wen2021full, wen2018widely}. Finally, the critical limitation of NSAF and its variants, poor performance under non-Gaussian impulsive noise, has driven the development of robust subband adaptive filtering (RSAF) algorithms.

Notably, all the aforementioned subband adaptive filtering algorithms and their variants exhibit satisfactory performance only in Gaussian noise environments. In non-Gaussian noise scenarios, the estimation performance of both the NSAF algorithm and its derivatives degrades significantly. In practical applications, system measurements are often corrupted by outliers from unknown sources, which may be man-made or natural. For instance, in teleconferencing systems, outliers may originate from sounds such as pen drops, door openings, or chair movements \cite{georgiou2002alpha}; in underwater acoustic communication, they can result from biological activities or ice-cracking noise \cite{bouvet2002comparison}; and in atmospheric monitoring, lightning and thunderstorms may introduce such disturbances \cite{wang2023application}. To enhance the robustness of adaptive algorithms against impulsive noise, it is essential to effectively detect and suppress outliers in measurement data. In recent years, numerous robust NSAF algorithms based on different learning criteria have been proposed \cite{zhao2023robust, zhao2023robust1, zhao2021robust, lu2016new, yu2016two, yu2019m, lu2021robust, shen2018two, ye2024p, ye2025p}; these algorithms not only effectively suppress impulsive interference but also achieve superior estimation performance compared to the conventional NSAF algorithm. Mainstream robust learning criteria include the mean absolute error (MAE) \cite{masry2002convergence}, least mean $p$-power (LMP) \cite{pei1994least}, mixed norm \cite{chambers1997robust}, logarithmic function-based criteria \cite{sayin2014novel}, exponential function-based criteria \cite{patel2016design}, hyperbolic function-based criteria \cite{wang2019logarithmic}, Lorentzian norm \cite{das2017lorentzian}, maximum versoria criterion (MVC) \cite{huang2017maximum}, M-estimate \cite{ye2022m, 9799531}, maximum correntropy criterion (MCC) \cite{zhao2011kernel}, generalized maximum correntropy criterion (GMCC) \cite{chen2016generalized}, minimum error entropy (MEE) \cite{li2020adaptive}, and kernel risk-sensitive loss (KRSL) criterion \cite{chen2017kernel}.

Robust subband adaptive filtering algorithms have attracted significant attention in the signal processing community over the past decade, yielding numerous impressive research findings. However, it should be noted that the learning criteria or impulsive noise suppression mechanisms employed in current robust subband filtering algorithms are still limited to common types. To the best of our knowledge, there is no comprehensive review of robust subband adaptive filtering algorithms. The purpose of this paper is to provide such a review, which comprehensively summarizes existing robust subband adaptive filtering algorithms based on the learning criteria or outlier suppression mechanisms they adopt. This work is highly meaningful for further guiding the development of new and efficient robust subband filtering algorithms and enriching the theory of robust adaptive filtering.

The remainder of this paper is organized as follows. Section 2 reviews the NSAF algorithm. Section 3 presents a comprehensive survey of robust subband adaptive filters. Section 4 provides several research insights, and the final section concludes this paper.

\section{Review of the NSAF Algorithm}
Consider a system identification problem as shown in Fig. 1, the desired signal contaminated by the additive noise $v(n)$ is given by
\begin{equation}
	\begin{split}
		\begin{array}{rcl}
			\begin{aligned}
				\label{006}
				d(n)=\bm{u}^{\text T}(n)\bm{w}_0+v(n),
			\end{aligned}
		\end{array}
	\end{split}
\end{equation}
where $\bm{u}(n)=\big[u(n),u(n-1),...,u(n-L+1)\big]^{\text T}$ is the input vector of length $L$, and $\bm{w}_0$ represents the impulse response coefficient vector of the unknown system. Additionally, $y(n)$ is the output of the adaptive filter $\bm{w}(n)$, and $e(n)=d(n)-y(n)$ denotes the estimation error signal. 
\begin{figure}[htb]
	\centering
	\includegraphics[scale=0.9] {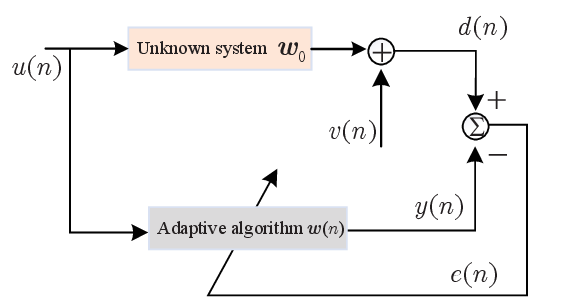}
	\vspace{-1em} \caption{Schematic diagram of adaptive filter-based system identification.}
	\label{Fig0}
\end{figure}

The tap coefficients of the adaptive filter are adjusted by the adaptive filtering algorithm according to an optimization criterion, allowing the adaptive filter to converge to a steady-state with characteristics similar to the true system. As is well known, the LMS algorithm based on the MMSE criterion has become one of the most popular adaptive filtering algorithms due to its simple structure and superior performance \cite{farhang2013adaptive}. However, the LMS algorithm converges slowly when the input signal to the filter is highly colored; the underlying reason is the large eigenvalue spread of the auto-correlation matrix of the colored input signal. To overcome this defect and accelerate the convergence of the algorithm, the NSAF algorithm based on subband decomposition technique and critical sampling strategy was proposed \cite{lee2004improving}. By whitening the original colored input signal using an analysis filter bank, it reduces the eigenvalue spread of the auto-correlation matrix of subband input signals, thereby achieving a faster convergence rate. Additionally, the critical sampling strategy allows the NSAF algorithm to maintain low computational complexity, close to that of the NLMS algorithm.
\begin{figure}[htb]
	\centering
	\includegraphics[scale=0.6] {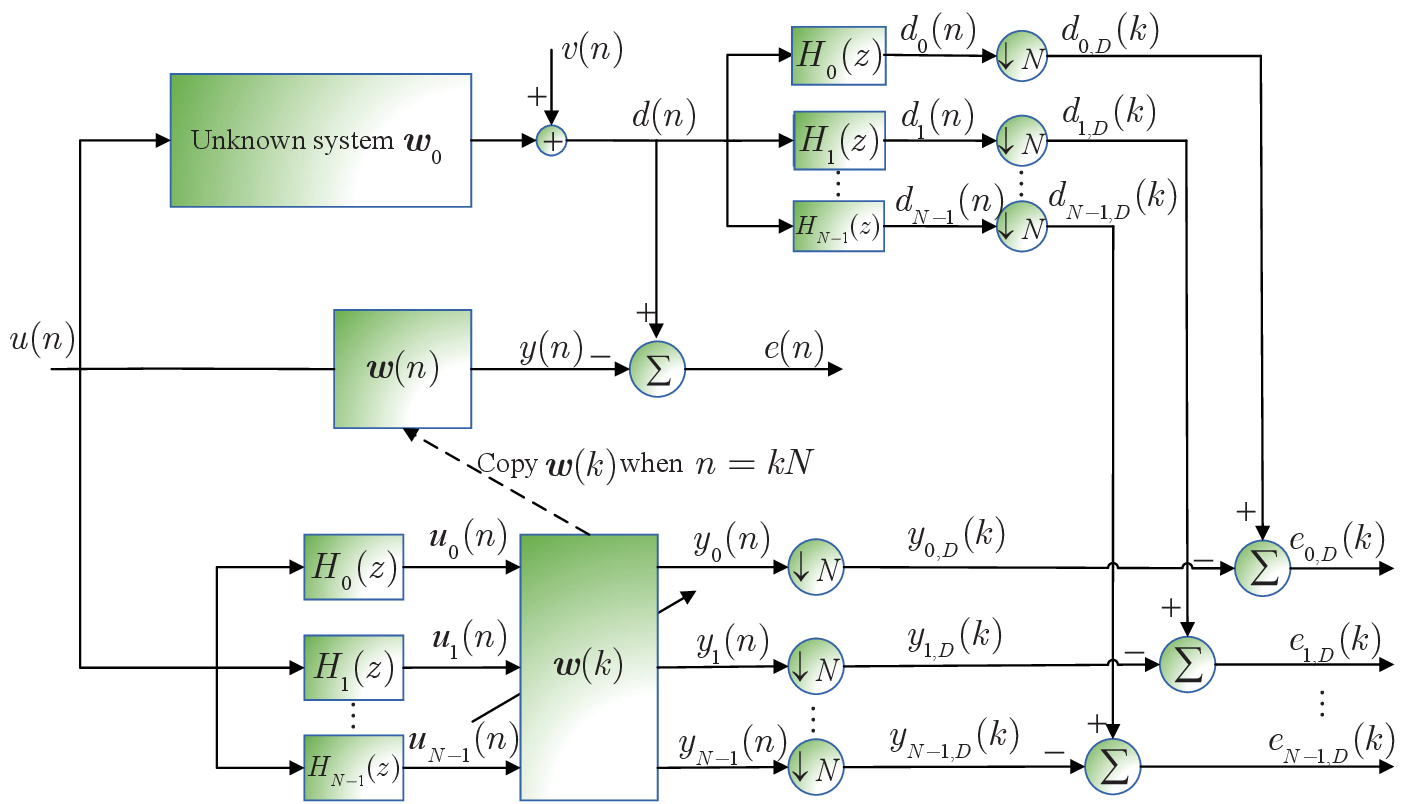}
	\vspace{-1em} \caption{Schematic diagram of the multi-band structure SAF based system identification.}
	\label{Fig0}
\end{figure} 

Fig. 2 illustrates the schematic diagram of system identification based on the multi-band structured SAF. The desired signal $d(n)$ and the input signal $u(n)$ are decomposed into multiple subband signals $d_i(n)$ and $u_i(n)$ through the analysis filter bank $\{H_i(z), i=0,1,...,N-1\}$, respectively; here, $N$ denotes the number of subbands. The output signal $y_i(n)$ is obtained by filtering $u_i(n)$ through an adaptive filter with tap-weight vector $\bm{w}(k)=[w_1(k),w_2(k),...,w_L(k)]^{\text T}$. Then, the signals $y_i(n)$ and $d_i(n)$ are critically decimated to yield the decimated subband signals $y_{i,D}(k)$ and $d_{i,D}(k)$ with a lower sampling rate, respectively, where $y_{i,D}(k)=\bm{u}_i^{\text T}(k)\bm{w}(k)$, $\bm{u}_i(k)=[u_i(kN),u_i(kN-1),...,u_i(kN-L+1)]^{\text T}$, and $d_{i,D}(k)=d_i(kN)$. From these, the decimated subband error signal $e_{i,D}(k)$ for each subband can be obtained as
\begin{equation}
	\begin{split}
		\begin{array}{rcl}
			\begin{aligned}
				\label{007}
				e_{i,D}(k)&=d_{i,D}(k)-y_{i,D}(k)=d_{i,D}(k)-\bm{u}_i^{\text T}(k)\bm{w}(k).
			\end{aligned}
		\end{array}
	\end{split}
\end{equation}
Note that $n$ and $k$ denote the original and decimated sequences, respectively. The weight update equation of the NSAF algorithm is given in \eqref{002}. Notably, the weight update form of the NSAF algorithm is similar to that of the NLMS algorithm. In fact, the NSAF algorithm is a generalization of the NLMS algorithm in the subband domain.  
\section{Robust NSAF Algorithms}
Note that the NSAF algorithm is designed based on the Gaussian noise assumption, whereas in practice, noise usually follows non-Gaussian distributions, especially impulsive ones, thus causing severe degradation in the performance of the NSAF algorithm. Over the past decade, numerous RSAF algorithms have been proposed to suppress the aforementioned noise. Existing schemes can be broadly classified into five main categories: (1) RSAF based on low-order statistics; (2) RSAF based on M-estimators; and (3) RSAF based on information-theoretic learning (ITL); (4) RSAF based on nonlinear losses; (5) RSAF based on adaptive networks. Detailed descriptions of each category are provided in the following subsections.
\subsection{RSAF based on Low-order statistics}
As we all know, the sign algorithms (SAs) based on the $L_1$-norm optimization are robust against impulsive interference. Inspired by the affine projection SA (APSA) \cite{shao2010affine}, Ni and Li developed the sign subband adaptive filter (SSAF) algorithm \cite{ni2010variable} by integrating SA mechanism into the multiband-structured subband adaptive filter. The SSAF algorithm can be considered as a constrained optimization problem, i.e., 
\begin{equation}
	\begin{split}
		\begin{array}{rcl}
			\begin{aligned}
				\label{009}
				&\text{min}\;\;\lvert\lvert \bm{d}_D(k)-\bm{U}^{\text T}(k)\bm{w}(k+1)\lvert\lvert_1\\&	\text{s.t.}\;\; \lvert\lvert \bm{w}(k+1)-\bm{w}(k)\lvert\lvert_2^2\leq\mu^2,
			\end{aligned}
		\end{array}
	\end{split}
\end{equation}
and its tap-weight vector update equation can be expressed as
\begin{equation}
	\begin{split}
		\begin{array}{rcl}
			\begin{aligned}
				\label{010}			
				&{\bm w}(k+1)={\bm w}(k)+\mu\frac{\bm{U}(k)\text{sgn}\big(\bm{e}_D(k)\big)}{\sqrt{\text{sgn}(\bm{e}_D^{\text T}(k))\bm{U}^{\text T}(k)\bm{U}(k)\text{sgn}\big(\bm{e}_D(k)\big)+\delta}},
			\end{aligned}
		\end{array}
	\end{split}
\end{equation}
where $\lvert\lvert .\lvert\lvert_1$ and $\delta$ represent the $L_1$-norm of a vector and the regularisation parameter, respectively, $\bm{d}_D(k)=[d_{0,D}(k),d_{1,D}(k)\\...,d_{N-1,D}(k)]^{\text T}$ denotes the subband desired vector, $\bm{U}(k)=[\bm{u}_0(k),\bm{u}_1(k),...,\bm{u}_{N-1}(k)]$ indicates the subband input matrix, and $\bm{e}_D(k)=\bm{d}_D(k)-\bm{U}^{\text T}(k)\bm{w}(k)=[e_{0,D}(k),e_{1,D}(k)....,e_{N-1,D}(k)]^{\text T}$ is the subband error vector. 

Then, based on the energy conservation relation \cite{sayed2003fundamentals}, Price's theorem \cite{zhang2014transient}, and some assumptions, Yu et al. constructed the theoretical steady-state mean-square deviation (MSD) solution of the SSAF algorithm \cite{yu2016steady}. However, the above work does not provide a closed-form solution for the steady-state MSD and requires high computational complexity. A more accurate closed-form solution of the steady-state MSD for the SSAF algorithm was derived using Price's theorem and the chi-square distribution \cite{shin2017steady}. To reduce the computational complexity of the SSAF algorithm, Cho el al. proposed the subband subset selection-based SSAF (SS-SSAF) algorithm \cite{cho2018variable}, which ensures that the MSD of each subband tends to decrease at each iteration. To reduce the steady-state error of the SSAF algorithm, Ni and Li proposed a variable regularization parameter SSAF (VRP-SSAF) algorithm by replacing $\delta$ in \eqref{010} with $\delta(k)$. Similarly, Shi and Zhao proposed the improved VRP-SSAF (IVPR-SSAF) algorithm via minimizing the upper bound of MSD of the SSAF algorithm \cite{shi2019improved}, which achieves a lower steady-state error than the VRP-SSAF algorithm. 

Then, researchers have undertaken substantial and meaningful work addressing the fixed step-size problem in SSAF and SS-SSAF algorithms (namely, the inability to simultaneously achieve fast convergence and low steady-state error) and their performance degradation in sparse system identification tasks. In \cite{cho2018variable}, Cho el al. developed a variable step-size SS-SSAF (VSS-SS-SSAF) algorithm by minimizing the MSD at every iteration. In \cite{kim2013sign}, Kim et al. proposed a VSS SSAF algorithm by minimizing the $L_1$-norm of the a posteriori subband error under a box-constraint on the step-size. In \cite{shin2013variable}, a novel VSS SSAF (NVSS-SSAF) algorithm was proposed by minimizing the upper bound of MSD of SSAF algorithm. However, this algorithm is less practical as it requires known noise variance and the convergence performance is more sensitive to preselected parameters. To fully utilize the structural advantages of subband filters, the band-dependent VSS-SSAF algorithm (BDVSS-SSAF) achieves a faster convergence rate and lower steady-state misadjustment than the NVSS-SSAF algorithm; in this algorithm,  each subband-level VSS is obtained by minimizing the upper bound of the MSD of the SSAF \cite{yoo2014band}. In 2017, Wen et al. developed a new robust VSS-SSAF (RVSS-SSAF) algorithm \cite{wen2017robust}, which can maintain excellent tracking performance when the unknown system undergoes sudden changes while achieving better performance than the SSAF algorithm in terms of convergence rate and steady-state misadjustment. In addition, to improve the convergence rate of the SSAF algorithm when identifying sparse systems, two different proportionate strategies were introduced into the SSAF structure, generating the proportionate SSAF (PSSAF) and improved proportionate SSAF (IPSSAF) algorithms \cite{seo2015proportionate}. To reduce the steady-state misadjustment of the SSAF algorithm when identifying sparse systems, Guo and Guan proposed the zero-attracting SSAF (ZA-SSAF) algorithm \cite{guo2019zero}, and a $L_0$-norm SSAF ($L_0$-SSAF) algorithm was developed benefiting from $L_0$-norm penalty for the weight vector \cite{choi2014new}. Moreover, Huo et al. proposed the proportionate ZA-SSAF (PZASSAF) algorithm \cite{huo2022improved}, which achieves a faster convergence rate than the ZA-SSAF algorithm by utilizing a proportionate matrix to assign different step-sizes to the filter coefficients.

Due to the slow convergence of the SSAF algorithm and the fact that its convergence rate is independent of the number of subbands, Ni et al. proposed the affine projection SSAF (AP-SSAF) algorithm, which effectively accelerates the convergence rate of the SSAF algorithm by reusing several previous input vectors \cite{ni2012affine, ni2014two}. The AP-SSAF algorithm can be considered as a constrained optimization problem; that is,
\begin{equation}
	\begin{split}
		\begin{array}{rcl}
			\begin{aligned}
				\label{010_b}
				&\text{min}\;\;\lvert\lvert \bm{d}_p(k)-\bm{U}^{\text T}_p(k)\bm{w}(k+1)\lvert\lvert_1\\&	\text{s.t.}\;\; \lvert\lvert \bm{w}(k+1)-\bm{w}(k)\lvert\lvert_2^2\leq\mu^2,
			\end{aligned}
		\end{array}
	\end{split}
\end{equation}
where $\bm{d}_p(k)=[\bm{d}_{0}^{\text T}(k),\bm{d}_{1}^{\text T}(k)....,\bm{d}_{N-1}^{\text T}(k)]^{\text T}$ and $\bm{U}_p(k)=[\bm{U}_0(k),\bm{U}_1(k),...,\bm{U}_{N-1}(k)]$ denotes the subband desired matrix and subband input signal matrix, respectively, and then by utilizing Lagrange multipliers method, the weight vector update equation of the AP-SSAF can be described as
\begin{equation}
	\begin{split}
		\begin{array}{rcl}
			\begin{aligned}
				\label{010_c}			
				&{\bm w}(k+1)={\bm w}(k)+\mu\frac{\bm{U}_p(k)\text{sgn}[\bm{e}_p(k)]}{\lvert\lvert\bm{U}_p(k)\text{sgn}[\bm{e}_p(k)]\lvert\lvert_2},
			\end{aligned}
		\end{array}
	\end{split}
\end{equation}
where the subband error vector can be calculated by $\bm{e}_p(k)=\bm{d}_p(k)-\bm{U}_p^{\text T}(k)\bm{w}(k)$. 
\begin{figure}[htb]
	\centering
	\includegraphics[scale=1.6] {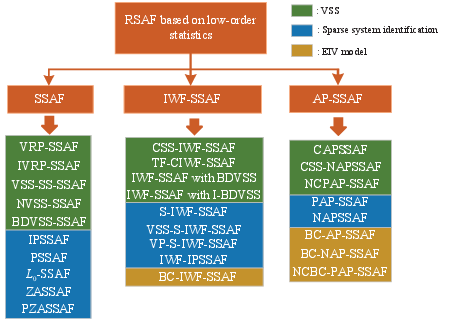}
	\vspace{-1em} \caption{Classiﬁcation of RSAF based on low-order statistics.}
	\label{Fig00}
\end{figure}

Clearly, the AP-SSAF algorithm also suffers from a fixed step-size compromise problem in that it cannot simultaneously achieve both fast convergence and low steady-state error. To solve this problem, Lu and Zhao proposed the convex combination AP-SSAF (CAPSSAF) algorithm \cite{lu2016adaptive}; however, the convex combination strategy incurs substantial computational overhead. Moreover, the authors further incorporated the weight transfer approach into the CAPSSAF framework to enhance its performance. In \cite{liu2019robust}, Liu and Zhao developed a novel APSSAF (NAPSSAF) algorithm, which achieves better performance than the APSSAF algorithm by utilizing the $L_1$-norm of the subband posterior error vector to construct the constrained optimization problem. To solve the fixed step-size problem of the NAPSSAF algorithm, a combined step-size NAPSSAF (CSS-NAPSSAF) algorithm was further proposed. In addition, to improve the convergence performance of the AP-SSAF algorithm in sparse systems, the proportionate AP-SSAF (PAP-SSAF) algorithm was proposed in \cite{1}. Furthermore, to address the contradiction caused by the fixed step-size in the PAP-SSAF algorithm's performance, An et al. proposed a normalized combination PAP-SSAF (NCPAP-SSAF) algorithm \cite{an2021normalized}, which can be regarded as the convex combination version of the PAP-SSAF algorithm. Additionally, to remove the estimation bias caused by input noise, an unbiased criterion-based bias-compensated AP-SSAF (BC-AP-SSAF) algorithm was developed \cite{liu2022affine}. Similarly, based on the NAP-SSAF and NCPAP-SSAF frameworks, the bias-compensated NAP-SSAF (BC-NAP-SSAF) algorithm and bias-compensated NCPAP-SSAF (NCBC-APA-SSAF) algorithms were proposed in \cite{liu2023novel} and \cite{zhang2025novel}, respectively. 

Since the subband filter has a multiband structure, considering the diversity of subband information, Yu et al. proposed an individual weighting factor SSAF (IWF-SSAF) algorithm \cite{yu2016novel}, in which the individual weighting factor of each subband is only related to the subband input signal power, and thus it obtains a faster convergence rate than the SSAF algorithm. The weight vector update equation of the IWF-SSAF algorithm is 
\begin{equation}
	\begin{split}
		\begin{array}{rcl}
			\begin{aligned}
				\label{010_d}			
				&{\bm w}(k+1)={\bm w}(k)+\mu\sum_{i=0}^{N-1}\frac{\bm{u}_i(k)\text{sgn}({e_{i,D}(k)})}{\sqrt{\bm{u}_i^{\text T}(k)\bm{u}_i(k)+\delta}}.
			\end{aligned}
		\end{array}
	\end{split}
\end{equation}

On the basis of the IWF-SSAF algorithm, some improved algorithms have been successively proposed for identifying sparse system \cite{yu2016novel, liu2022family, yu2021sparsity}, overcoming the performance limitation of fixed step size \cite{yu2017novel, kim2017delayless}, eliminating path delay of signals \cite{kim2017delayless}, estimation bias due to input noise \cite{liu2023bias,liu2023statistics,zhao2021bias}, and active impulsive noise control system \cite{kim2020delayless}. Overall, we have summarized some revolutionary years for the SSAF based algorithms in Table I. Additionally, in Fig. 3, existing SSAF algorithms are classified according to VSS strategies, sparse system identification, and errors-in-variables (EIV) models for better readability.
\begin{table}[htp]
	\renewcommand\arraystretch{1.2}
	\tabcolsep = 0.5cm
	
	\setlength{\abovecaptionskip}{0cm}
	\setlength{\belowcaptionskip}{0cm}
	\begin{center}
		\caption{Improtant years for SSAF algorithms.}
		\begin{tabular}{c c c c c} 
			\hline
			Year &Authors  &Contribution &References \\			
			\hline
			2010 & Ni et al. & SSAF and VRP-SSAF & \cite{ni2010variable} \\
			2012 & Ni et al.  & AP-SSAF & \cite{ni2012affine} \\
			2013 & Kim et al. &  VSS-SSAF & \cite{kim2013sign} \\
			2013 & Shin et al. & NVSS-SSAF & \cite{shin2013variable} \\
			2014 & Yoo et al. & BDVSS-SSAF & \cite{yoo2014band} \\
			2014 & Young-Seok Choi & $L_0$-SSAF & \cite{choi2014new} \\
			2015 & Seo et al.  & PSSAF and IPSSAF & \cite{seo2015proportionate} \\
			2016 & Yu et al. & IWF-SSAF and IWF-IPSSAF & \cite{yu2016novel} \\
			2016 & Lu et al. & CAPSSAF & \cite{lu2016adaptive} \\
			2016 & Liu et al. & PAP-SSAF & \cite{1} \\
			2016 & Yu et al. &  Performance analysis of SSAF & \cite{yu2016steady} \\
			2017 & Yu et al. & CSS-IWF-SSAF and TF-CIWF-SSAF & \cite{yu2017novel} \\
			2017 & Kim et al. & IWF-SSAF with BDVSS & \cite{kim2017delayless} \\
			2017 & Wen et al. & RVSS-SSAF & \cite{wen2017robust} \\
			2017 & Shin et al. & Novel performance analysis of SSAF & \cite{shin2017steady} \\
			2018 & Cho et al. & SS-SSAF and VSS-SS-SSAF & \cite{cho2018variable} \\
			2019 & Liu et al. & NAPSSAF and CSS-NAPSSAF & \cite{liu2019robust} \\
			2019 & Shi et al. & IVRP-SSAF & \cite{shi2019improved} \\
			2019 & Guo et al. & ZA-SSAF & \cite{guo2019zero} \\
			2020 & Kim et al. & Delayless block IWF-SSAF with I-BDVSS & \cite{kim2020delayless} \\
			2021 & An et al. & NCPAP-SSAF & \cite{an2021normalized} \\
			2021 & Yu et al. & S-IWF-SSAF & \cite{yu2021sparsity} \\
			2021 & Zhao et al. & BC-IWF-SSAF & \cite{zhao2021bias} \\
			2022 & Liu et al. & VP-S-IWF-SSAF and VSS-S-IWF-SSAF & \cite{liu2022family} \\
			2022 & Liu et al. & BC-AP-SSAF & \cite{liu2022affine} \\
			2022 & Huo et al. & Proportionate ZA-SSAF & \cite{huo2022improved} \\
			2023 & Liu et al. & NAP-SSAF and BC-NAP-SSAF & \cite{liu2023novel} \\
			2023 & Liu et al. & Performance analysis of IWF-SSAF under EIV & \cite{liu2023statistics} \\
			2023 & Liu et al. &  Performance analysis of BC-IWF-SSAF & \cite{liu2023bias} \\
			2025 & Zhang et al. & NCBC-APA-SSAF & \cite{zhang2025novel} \\
			
			\hline
		\end{tabular}
	\end{center}
\end{table}
\begin{figure}[htb]
	\centering
	\includegraphics[scale=0.6] {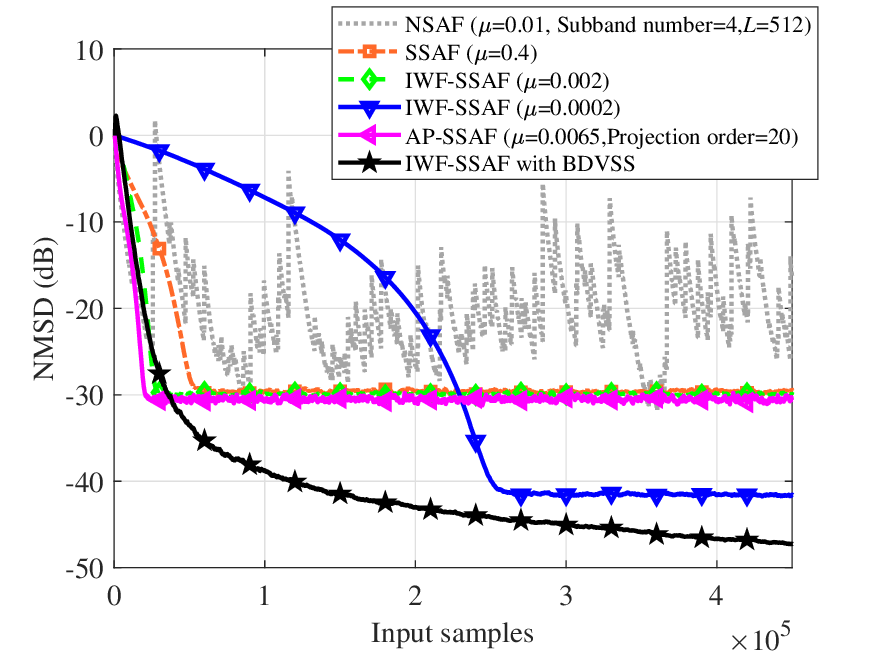}
	\vspace{-1em} \caption{NMSDs of the algorithms under $\alpha$-stable noise with $\alpha=1.2$.}
	\label{Fig0}
\end{figure} 

For a fair comparison, the normalized MSD (NMSD) is usually employed as a
performance measure, which is defined by
\begin{equation}
	\begin{split}
		\begin{array}{rcl}
			\begin{aligned}
				\label{017}			
				\text{NMSD}=20\text{log}_{10}\text{E}\Big\{\frac{\lvert\lvert \bm{w_0-{\bm w}(k)}\lvert\lvert_2}{\lvert\lvert \bm{w}_0\lvert\lvert_2}\Big\}. \nonumber
			\end{aligned}
		\end{array}
	\end{split}
\end{equation}
The unknown system $\bm{w}_0$ is consistent with that in Fig. 9 of \cite{ye2024p}. The input signal is generated by a zero-mean Gaussian noise through a first-order auto-regressive model at with a pole at 0.9. In Fig. 4, we compare the NMSD performance curves of the NSAF, SSAF, IWF-SSAF, AP-SSAF, and IWF-SSAF with BDVSS algorithms under $\alpha$-stable noise. As illustrated, the NSAF algorithm lacks robustness against impulsive noise. Although the SSAF algorithm achieves stable convergence, its convergence rate is slower than those of the IWF-SSAF and AP-SSAF algorithms. Notably, despite the fast convergence rate of the AP-SSAF algorithm, its reliance on historical data leads to a much higher computational complexity than the SSAF algorithm, and it still suffers from the inherent contradiction of fixed step-size. By addressing the fixed-step-size issue, the IWF-SSAF with BDVSS algorithm simultaneously achieves a fast convergence rate and a low steady-state error.

\subsection{RSAF based on M-estimators}
Although the RSAF algorithms based on SSAF structure achieve robustness against impulsive noise, it fails to utilize the amplitude information of the subband error signal for filter weight updating, which results in a slow convergence rate. By contrast, the M-estimation based RSAF algorithm effectively utilizes the amplitude information of the subband error signal, which greatly improves its convergence performance. The M-estimation strategy introduces a threshold parameter to determine whether subband error signals are contaminated by impulsive interference, so as to realize robustness against impulsive noise. Specifically, when the subband error signal is corrupted by outliers, the iteration of filter weights is suspended to avoid erroneous gradient information caused by outliers. In \cite{zheng2016affine}, the AP M-estimate subband adaptive filtering (APM-SAF) algorithm was proposed, which employs the Hampel three-part redescending M-estimate function and AP strategy to achieve robustness and good convergence performance under impulsive noise. Although the APM-SAF algorithm converges faster than the AP-SSAF algorithm, it incurs a notably higher computational cost. Additionally, the APM-SAF algorithm reduces to the modiﬁed Huber-based M-estimate
	 NSAF (M-NSAF) algorithm \cite{yu2019m} when the AP order being 1. In \cite{yu2019m}, Yu et al. thoroughly analyzed the convergence conditions of the M-NSAF algorithm via vectorization and Kronecker product operations, and established theoretical models for transient and steady-state performance. The weight update rule of the M-NSAF algorithm is given by
\begin{equation}
	\begin{split}
		\begin{array}{rcl}
			\begin{aligned}
				\label{018_0}			
				\bm{w}(k+1)=\bm{w}(k)+\mu\sum_{i=0}^{N-1}\frac{T^{'}(e_{i,D}(k))\bm{u}_i(k)}{\lvert\lvert \bm{u}_i(k)\lvert\lvert ^2+ \delta},
			\end{aligned}
		\end{array}
	\end{split}
\end{equation}
\begin{equation}
	\label{018_00}
	T^{'}(e_{i,D}(k))=
	\left\{ \begin{aligned}
		&e_{i,D}(k),\;\;\;\;\;\;\;\;\;\;\;\;\;\;\;\; \text{ if } \lvert e_{i,D}(k)\lvert\leq \epsilon\\ 
		&0, \;\;\;\;\;\;\;\;\;\;\;\;\;\;\;\;\;\;\;\;\;\;\;\;\;\; \text{otherwise},
	\end{aligned} \right.
\end{equation}
where $\epsilon$ denotes a threshold parameter, and $T^{'}(e_{i,D}(k))$ represents the score function. Obviously, if an outlier exists in the subband error signal $e_{i,D}(k)$, i.e., $e_{i,D}(k)>\epsilon$, then $T^{'}(e_{i,D}(k))$ is assigned a value of zero. This prevents outliers from affecting the filter adaptation process. In general, a smaller value of \(\epsilon\) yields stronger robustness against impulsive noise but degrades the convergence performance. Conversely, a larger \(\epsilon\) weakens the algorithm’s ability to resist impulsive noise. Furthermore, the APM-SAF (using the Hampel score function) and M-NSAF (using the Huber score function) algorithms suffer performance degradation in Gaussian noise environments. To achieve favorable performance under both Gaussian and impulsive noise, the Tukey’s biweight-based NSAF (Tb-NSAF) algorithm was presented in \cite{li2025enhanced}. Although the weight update formula of the Tb-NSAF algorithm is identical to that of the M-NSAF algorithm, its score function adopting the Tukey’s biweight structure is distinct from \eqref{018_00} and can be further expressed as:
\begin{equation}
	\label{018_2}
	T^{'}(e_{i,D}(k))=
	\left\{ \begin{aligned}
		&e_{i,D}(k)\big(1-(e_{i,D}(k)/\epsilon)^2\big), \text{ if } \lvert e_{i,D}(k)\lvert\leq \epsilon\\ 
		&0, \;\;\;\;\;\;\;\;\;\;\;\;\;\;\;\;\;\;\;\;\;\;\;\;\;\;\;\;\;\;\;\;\;\;\;\;\;\;\; \text{otherwise},
	\end{aligned} \right.
\end{equation}
where the threshold parameter $2\leq \epsilon\leq 8$ and directly governs the robustness of the Tb-NSAF algorithm against impulsive noise.

Obviously, the APM-SAF, M-NSAF and Tb-NSAF algorithms suffer performance limitations in the following five scenarios: 1) fixed step-size; 2) sparse system identification; 3) fixed threshold parameter; 4) EIV model; 5) censored regression (CR) model. To address these issues, researchers have proposed numerous effective improved algorithms.

Case 1) Fixed step-size

The M-NSAF algorithm with a fixed step-size cannot achieve both fast convergence rate and low steady-state error. To solve this problem, by minimizing the squared a posteriori subband error and incorporating an improved proportionate matrix, the VSS proportionate M-NSAF (VSS-M-PNSAF) algorithm \cite{yu2019m} outperforms the M-NSAF algorithm in terms of convergence rate and steady-state error. By employing the modified Huber function and log-penalty criterion, the sparsity-aware robust NSAF with alternating parameter optimization (AOP-SA-RNSAF), presented in \cite{yu2022sparsity}, delivers prominent impulsive noise robustness as well as desirable convergence and steady-state performance. In \cite{yu2023robust}, the robust proportionate SAF with optimal variable step-size (OVSS-R-PSAF) algorithm minimizes the mean square deviation at each iteration, thus achieving fast convergence and low steady-state error than the AOP-SA-RNSAF algorithm. In \cite{li2025novel}, the novel robust filter weights-based VSS NSAF (R-WVSS-NSAF) algorithm based on the modified Huber function allocates optimal step-sizes for individual filter weights, thus realizing rapid convergence and low steady-state error. In \cite{yu2016robust}, Yu et al. proposed the robust VSS NSAF (RVSS-NSAF) algorithm by integrating Huber’s cost function into the SAF. This subband cost function can be expressed as
\begin{equation}
	\begin{split}
		\begin{array}{rcl}
			\begin{aligned}
				\label{025_A}			
				J(k)=\sum_{i=0}^{N-1} \rho\Big(\frac{e_{i,D}(k)}{\lvert\lvert \bm{u}_i(k)\lvert\lvert}\Big),
			\end{aligned}
		\end{array}
	\end{split}
\end{equation}
\begin{equation}
	\label{025_A1}
	\rho(\vartheta)=
	\left\{ \begin{aligned}
		&\vartheta^2/2,\;\;\;\;\;\;\;\;\;\;\;\;\; \text{ if } \lvert \vartheta\lvert\leq \sqrt{\epsilon}\\ 
		&\sqrt{\epsilon}\lvert \vartheta\lvert-\epsilon/2, \;\;\;\;\;\; \text{otherwise},
	\end{aligned} \right.
\end{equation}
where $\epsilon>0$ denotes the cutoff parameter. Based on the gradient descent method, the weight update rule is
\begin{equation}
	\label{025_A2}
	\bm{w}(k+1)=\bm{w}(k)+
	\left\{ \begin{aligned}
		&\sum_{i=0}^{N-1} \frac{\bm{u}_i(k)e_{i,D}(k)}{\lvert\lvert \bm{u}_i(k)\lvert\lvert^2},\;\;\; \text{ if }\frac{\lvert e_{i,D}(k)\lvert}{\lvert\lvert \bm{u}_i(k)\lvert\lvert}\leq \sqrt{\epsilon_i(k)}\\ 
		&\sum_{i=0}^{N-1} \frac{\sqrt{\epsilon_i(k)}\bm{u}_i(k)\text{sign}(e_{i,D}(k))}{\lvert\lvert \bm{u}_i(k)\lvert\lvert},  \text{otherwise},
	\end{aligned} \right.
\end{equation}
\begin{equation}
	\begin{split}
		\begin{array}{rcl}
			\begin{aligned}
				\label{025_A3}			
				\epsilon_i(k+1)=\zeta\epsilon_i(k)+(1-\zeta)\text{min}\{e_{i,D}^2(k)/\lvert\lvert \bm{u}_i(k)\lvert\lvert^2,\epsilon_i(k)\},
			\end{aligned}
		\end{array}
	\end{split}
\end{equation}
where $\zeta$ denotes the forgetting factor. Interestingly, as shown in \eqref{025_A2}, the RVSS-NSAF algorithm operates in the NSAF mode with a unit step-size when no impulsive noise occurs; conversely, it operates in the SSAF mode with a variable step-size $\sqrt{\epsilon_i(k)}$. Unfortunately, the SSAF algorithm fails to utilize the amplitude information of the subband error signal for updating the filter weight vector, resulting in poor convergence performance. To solve this problem, a robust VSS affine projection SAF (RVSS-APSAF) algorithm was presented in \cite{nam2018robust}. 

Case 2) Sparse system identification

To improve the convergence of the APM-SAF algorithm to identify sparse systems, the improved proportionate APM-SAF (IP-APM-SAF) algorithm \cite{zheng2016affine} allocates different step-sizes to each filter coefficient by utilizing a proportionate matrix, thereby achieving a faster convergence rate. However, the IP-APM-SAF algorithm, which is based on the AP structure, suffers from high computational complexity due to the matrix inversion operation. Similarly, both VSS-M-PNSAF and OVSS-R-PSAF employ the proportionate strategy to accelerate convergence in sparse system identification. In \cite{yu2022sparsity}, the AOP-SA-RNSAF algorithm with sparsity-aware strategy achieves good steady-state performance in sparse system identification. In addition, the $L_1$-norm constrained normalized M-estimate subband adaptive filter ($L_1$-CNMSAF) algorithm \cite{xu2024robust} achieves a lower steady-state error than CNMSAF algorithm under sparse conditions.

Case 3) Fixed threshold parameter

The threshold parameter $\epsilon$ governs the convergence performance and impulsive noise robustness of M-estimate based RSAF algorithms. However, as a hyperparameter, \(\epsilon\) has to be determined empirically by researchers. To address this issue, Li et al. proposed the  adaptive parameter $\epsilon$
Tb-NSAF (ATb-NSAF) algorithm \cite{li2025enhanced}, where the  time-varying parameter $\epsilon_i(k)$ can be calculated by
\begin{equation}
	\begin{split}
		\begin{array}{rcl}
			\begin{aligned}
				\label{017_1}			
				\epsilon_i(k)=\frac{|e_{i,D}(k)|+1}{|e_{i,D}(k)|+\delta}.
			\end{aligned}
		\end{array}
	\end{split}
\end{equation}

Case 4) EIV model

When input data is contaminated by noise, the M-NSAF algorithm produces biased estimates, leading to deteriorated performance. To slove this problem, the bias-compensation M-NSAF (BC-M-NSAF) algorithm based on the unbiased criterion was presented to reduce the estimation error \cite{zheng2020robust}. The influence of input noise on the mean-square performance of the NSAF algorithm was analyzed in \cite{zheng2020influence}. Different from the bias-compensation method, the robust total least mean M-estimate NSAF (TLMM-NSAF) algorithm \cite{zhao2025robust3} also achieves favorable performance under the EIV model.

Case 5) CR model

Practical data collection systems suffer from limited observation ranges caused by intrinsic saturation, which censors output data falling outside the measurable scope, which is known as the CR model. Under the CR model, the steady-state performance of the M-NSAF algorithm degrades drastically. To further improve the steady-state accuracy of the algorithm, Liu et al. proposed the robust censored regression M-NSAF (R-CR-M-NSAF) algorithm and established its theoretical steady-state learning model \cite{xu2024robust}.

\begin{figure}[htb]
	\centering
	\includegraphics[scale=1.2] {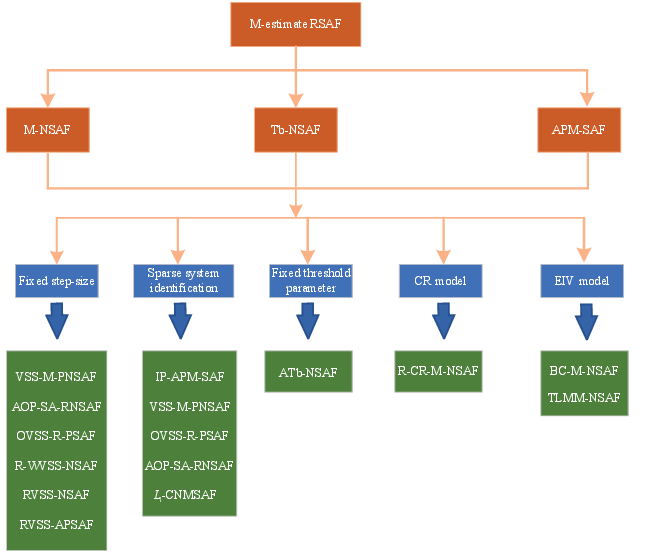}
	\vspace{-1em} \caption{Classiﬁcation of RSAF based on  M-estimators.}
	\label{Fig4}
\end{figure} 

In summary, Fig. 5 illustrates the classification of several important M-estimate RSAF algorithms with respect to fixed step-size, sparse system identification, fixed threshold parameters, the CR model and the EIV model.
\subsection{RSAF based on ITL}
Besides the RSAF algorithm discussed above, subband adaptive filtering algorithms based on the ITL approaches are also widely adopted to achieve robustness against impulsive noise. In \cite{yu2016two}, Yu et al. combined the MCC with the subband structure and proposed the MCC SAF (MCC-SAF) algorithm, which effectively addresses the issue that conventional SAF algorithms fail to achieve stable convergence in impulsive noise environments. The cost function of the MCC-SAF algorithm is defined as follows:
\begin{equation}
	\begin{split}
		\begin{array}{rcl}
			\begin{aligned}
				\label{017_2}			
				J_{\text{MCC}}(k)=\frac{1}{2\beta}\sum_{i=0}^{N-1}\text{exp}\Big[-\beta\frac{e_{i,D}^2(k)}{\lvert\lvert \bm{u}_i(k)\lvert\lvert^2}\Big],
			\end{aligned}
		\end{array}
	\end{split}
\end{equation}
where $\beta=1/2\sigma^2$ is the kernel parameter associated with the kernel bandwidth $\sigma$. Based on the stochastic gradient descent criterion, the weight update rule of the MCC-SAF algorithm is given by
\begin{equation}
	\begin{split}
		\begin{array}{rcl}
			\begin{aligned}
				\label{018}			
				\bm{w}(k+1)&=\bm{w}(k)+\mu\sum_{i=0}^{N-1}\frac{\bm{u}_i(k)e_{i,D}(k)}{\lvert\lvert \bm{u}_i(k)\lvert\lvert_2^2}\text{exp}\big[-\beta\frac{e_{i,D}^2(k)}{\lvert\lvert \bm{u}_i(k)\lvert\lvert_2^2}\big]\\&=\bm{w}(k)+\sum_{i=0}^{N-1}\mu_i(k)\frac{\bm{u}_i(k)e_{i,D}(k)}{\lvert\lvert \bm{u}_i(k)\lvert\lvert_2^2},
			\end{aligned}
		\end{array}
	\end{split}
\end{equation}
where $\mu_i(k)=\mu\text{exp}\big[-\beta\frac{e_{i,D}^2(k)}{\lvert\lvert \bm{u}_i(k)\lvert\lvert_2^2}\big]$. Clearly, the MCC-SAF algorithm can be considered as a variable steap-size SAF algorithm. When impulsive noise occurs, the value of $\text{exp}\big[-\beta\frac{e_{i,D}^2(k)}{\lvert\lvert \bm{u}_i(k)\lvert\lvert_2^2}\big]$ approaches zero. This prevents erroneous gradient information caused by outliers from being involved in the iteration of filter weights. On the other hand, $\mu_i(k)$ takes a very small value under such circumstances. As is well known, a small step-size enhances the algorithm's robustness to impulsive noise. Then, in \cite{xu2025statistical}, Xu et al. established the theoretical transient and steady-state models for the MCC-SAF algorithm.

To further improve the convergence rate of the MCC-SAF algorithm under impulsive interference, the AP-based MCC-SAF (MCC-APSAF) algorithm \cite{wang2016robust} utilizes historical subband input data to achieve a faster convergence rate than the MCC-SAF algorithm. Its cost function and weight update rule are formulated as
\begin{equation}
	\begin{split}
		\begin{array}{rcl}
			\begin{aligned}
				\label{021_1}			
				J(k)=&\frac{1}{2\beta}\text{sign}\big(\text{exp}[\bm{\Lambda}(k)\bm{E}(k)\bm{e}(k)]^{\text T}\big)\times\big(\bm{U}^{\text T}(k)\bm{U}(k)\big)^{-1}\text{exp}\big[-\beta\bm{\Lambda}(k)\bm{E}(k)\bm{e}(k)\big],
			\end{aligned}
		\end{array}
	\end{split}
\end{equation}
\begin{equation}
	\begin{split}
		\begin{array}{rcl}
			\begin{aligned}
				\label{021_2}			
				\bm{w}(k+1)=&\bm{w}(k)+\mu\bm{X}(k)\big(\bm{X}^{\text T}(k)\bm{X}(k)\big)^{-1}\times\bm{E}(k)\text{exp}\big[-\beta\bm{\Lambda}(k)\bm{E}(k)\bm{e}(k)\big],
			\end{aligned}
		\end{array}
	\end{split}
\end{equation}
where $\bm{E}(k)$ represents an error diagonal matrix, $\bm{\Lambda}(k)=\text{diag}(\bm{U}^{\text T}(k)\bm{U}(k))$ denotes a diagonal matrix, and
\[
\bm{U}_k = 
\begin{bmatrix}
	\bm{u}_0(k) & \bm{u}_1(k) & \cdots & \bm{u}_{N-1}(k) \\
	\bm{u}_0(k-1) & \bm{u}_1(k-1) & \cdots & \bm{u}_{N-1}(k-1) \\
	\vdots & \vdots & \ddots & \vdots \\
	\bm{u}_0(k-P+1) & \bm{u}_1(k-P+1) & \cdots & \bm{u}_{N-1}(k-P+1)
\end{bmatrix}.
\]
Clearly, the MCC-APSAF algorithm degenerates into the MCC-SAF algorithm when the projection order $P=1$. In addition, the computational complexity of the MCC-APSAF algorithm increases as $P$ rises.

It is worth noting that all the aforementioned MCC-based RSAF algorithms adopt the Gaussian kernel, which is only applicable to a narrow range of noise types. To address this issue, researchers further proposed the generalized MCC-NSAF (GMCNSAF) algorithm \cite{liu2022polynomial} based on the generalized Gaussian kernel function. The Gaussian kernel function is a special case of generalized Gaussian kernel function. The cost function and weight update rule of the GMCNSAF algorithm can be formulated as
\begin{equation}
	\begin{split}
		\begin{array}{rcl}
			\begin{aligned}
				\label{022}			
				J(k)=\sum_{i=0}^{N-1}\text{exp}\Big(-\beta\frac{\lvert e_{i,D}(k)\lvert^{\xi}}{\lvert\lvert \bm{u}_i(k)\lvert\lvert^2+\delta}\Big),
			\end{aligned}
		\end{array}
	\end{split}
\end{equation}
\begin{equation}
	\begin{split}
		\begin{array}{rcl}
			\begin{aligned}
				\label{022_1}			
				\bm{w}(k+1)=&\bm{w}(k)+\mu\sum_{i=0}^{N-1}\text{exp}\big(-\beta\frac{\lvert e_{i,D}(k)\lvert^{\xi}}{\lvert\lvert \bm{u}_i(k)\lvert\lvert^2+\delta}\big)\times\lvert e_{i,D}(k)\lvert^{\xi-1} \frac{\text{sign}(e_{i,D}(k))\bm{u}_i(k)}{\lvert\lvert \bm{u}_i(k)\lvert\lvert^2}.
			\end{aligned}
		\end{array}
	\end{split}
\end{equation}
This algorithm achieves a faster convergence rate than the MCC-NSAF algorithm. In addition, the GMCNSAF algorithm degenerates into the MCC-SAF algorithm when $\xi=2$.

However, it is hard for the MCC-NSAF algorithm to take into account both the fast convergence rate and low steady-state error with a ﬁxed kernel bandwidth $\sigma$. To solve this problem, Zhao at al. proposed an approach to adaptively combine two Gaussian kernel functions with different kernel bandwidths, which achieves fast convergence while maintaining a low steady-state error, i.e.,
\begin{equation}
	\begin{split}
		\begin{array}{rcl}
			\begin{aligned}
				\label{024_1}			
				J(k)=&\sum_{i=0}^{N-1}\Bigg\{\alpha_0\text{exp}\Big(-\frac{e_{i,D}^2(k)}{2\sigma_1^2\lvert\lvert \bm{u}_i(k)\lvert\lvert^2}\Big)+(1-\alpha_0)\text{exp}\Big(-\frac{e_{i,D}^2(k)}{2\sigma_2^2\lvert\lvert \bm{u}_i(k)\lvert\lvert^2}\Big)\Bigg\},
			\end{aligned}
		\end{array}
	\end{split}
\end{equation}
where $0\leq\alpha_0\leq1$ is the mixture coefficient, $\sigma_1$ and $\sigma_2$ represent the kernel bandwidths and $\sigma_1\leq \sigma_2$. Based on the stochastic gradient descent criterion, the weight update rule of the maximum mixture correntropy criterion NSAF (MMC-NSAF) algorithm \cite{zhao2023robust1} can be described as
\begin{equation}
	\begin{split}
		\begin{array}{rcl}
			\begin{aligned}
				\label{034_2}			
				&\bm{w}(k+1)=\bm{w}(k)+\mu\sum_{i=0}^{N-1}\Big\{\big[\frac{\alpha_0}{\sigma_1^2}\text{exp}(-\frac{e_{i,D}^2(k)}{2\sigma_1^2\lvert\lvert \bm{u}_i(k)\lvert\lvert^2})+\frac{1-\alpha_0}{\sigma_2^2}\text{exp}(-\frac{e_{i,D}^2(k)}{2\sigma_2^2\lvert\lvert \bm{u}_i(k)\lvert\lvert^2})\big]\times \frac{e_{i,D}(k)\bm{u}_i(k)}{\lvert\lvert \bm{u}_i(k)\lvert\lvert^2}\Big\}.
			\end{aligned}
		\end{array}
	\end{split}
\end{equation}

In 2002, Erdogmus and Príncipe presented the MEE criterion \cite{erdogmus2002generalized, erdogmus2002information}, which provides a solution for the mean square error (MSE) with more robustness for nonlinear system identification.  Inspired by this, Lu et al. proposed the MEE NSAF (MEE-NSAF) algorithm \cite{lu2016new}, the cost function is given by
\begin{equation}
	\begin{split}
		\begin{array}{rcl}
			\begin{aligned}
				\label{023}			
				J_{\text{MEE}}(k)=\frac{1}{M}\sum_{i=0}^{N-1}\sum_{j=k-M}^{k-1}\frac{\text{exp}\Big(-\lvert\lvert e_{i,D}(k)-e_{i,D}(j)\lvert\lvert^2/2\sigma^2\Big)}{\lvert\lvert\bm{u}_i(k)\lvert\lvert^2},
			\end{aligned}
		\end{array}
	\end{split}
\end{equation}
and the corresponding weight update rule is
\begin{equation}
	\begin{split}
		\begin{array}{rcl}
			\begin{aligned}
				\label{023_1}			
				&\bm{w}(k+1)=\bm{w}(k)+\frac{\mu}{2\sigma^2M}\sum_{i=0}^{N-1}\sum_{j=k-M}^{k-1}\frac{\text{exp}\Big(-\lvert\lvert e_{i,D}(k)-e_{i,D}(j)\lvert\lvert^2/2\sigma^2\Big)}{\lvert\lvert\bm{u}_i(k)\lvert\lvert^2}\big[e_{i,D}(k)-e_{i,D}(j)\big]\big[\bm{u}_i(k)-\bm{u}_i(j)\big].
			\end{aligned}
		\end{array}
	\end{split}
\end{equation}

Overall, the aforementioned ITL-based RSAF algorithms exhibit poor performance in the following scenarios: 1) fixed step-size; 2) sparse system identification; 3) EIV model. To tackle these issues, numerous solutions have been proposed by researchers.
\begin{figure}[htb]
	\centering
	\includegraphics[scale=1.1] {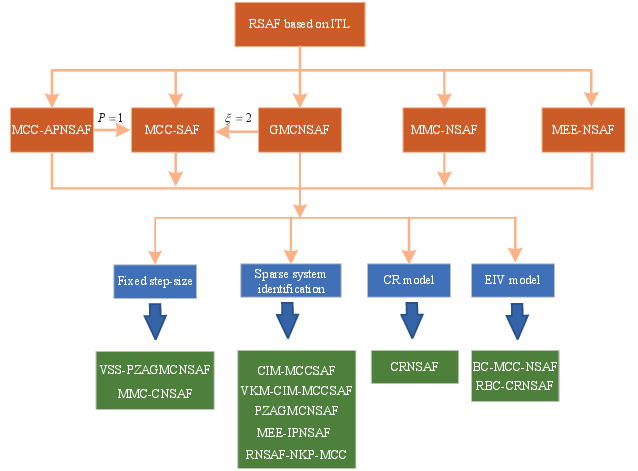}
	\vspace{-1em} \caption{  Classiﬁcation of RSAF based on ITL.}
	\label{Fig5}
\end{figure} 

Case 1) Sparse system identification

To reduce the steady-state error of the MCC-NSAF algorithm under sparse system, the correntropy-induced matric penalty MCC-SAF (CIM-MCCSAF) algorithm was proposed by Liu et al. \cite{liu2023normalized}. Subsequently, to address the performance compromise caused by the fixed kernel bandwidth $\sigma$, the authors proposed the band-dependent variable kernel width CIM-MCCSAF (VKW-CIM-MCCSAF) algorithm. It achieves a faster convergence rate and a lower steady-state error than the original CIM-MCCSAF algorithm. To further improve the steady-state performance of the GMCNSAF algorithm, the authors introduced the polynomial zero-attracting (PZA) term in \eqref{022}, yielding
\begin{equation}
	\begin{split}
		\begin{array}{rcl}
			\begin{aligned}
				\label{028_1}			
				J(k)=-\sum_{i=0}^{N-1}\text{exp}\Big(-\beta\frac{\lvert e_{i,D}(k)\lvert^{\xi}}{\lvert\lvert \bm{u}_i(k)\lvert\lvert^2+\delta}\Big)+\beta_1\sum_{n=0}^{L-1}\bm{\hat w}(k),
			\end{aligned}
		\end{array}
	\end{split}
\end{equation}
where $\beta_1$ is a positive value, and
\[
\bm{\hat w}(k)= 
\begin{cases}
	\dfrac{|w_n(k)|}{\bigl(1 + w_n(k)\bigr)^c}, & |w_n(k)| \leq \dfrac{1}{c-1}, \\[1.5em]
	\dfrac{|c-1|^{c-1}}{|c|^c}, & \text{otherwise}.
\end{cases}
\]
Based on the \eqref{028_1} and stochastic gradient descent criterion, the PZA GMCNSAF (PZAGMCNSAF) algorithm \cite{liu2022polynomial} obtains a lower steady-state error than the GMCNSAF algorithm. Additionally, by introducing a proportional matrix in \eqref{023} to assign an individual step-size to each filter coefficient, which yields the improved proportionate MEE-NSAF (MEE-IPNSAF) algorithm \cite{lu2016new} with a faster convergence rate than the MEE-NSAF algorithm. It is worth noting that acoustic channels are generally sparse with long impulse responses. The identification of such long acoustic channels suffers from high computational complexity and slow convergence. To improve the convergence performance, the authors adopt the nearest Kronecker product (NKP) decomposition technique to decompose the long channel identification problem into two subproblems, and accordingly propose the MCC-based robust NKP NSAF (RNSAF-NKP-MCC) algorithm \cite{ye2025nearest}. In sparse systems, this algorithm achieves a substantial improvement in convergence rate over the MCC-NSAF algorithm.

Case 2) Fxied step-size

Restricted by the fixed step-size, the PZAGMCNSAF algorithm fails to realize fast convergence and low steady-state error simultaneously. To address this limitation, the authors develop the variable step-size PZAGMCNSAF (VSS-PZAGMCNSAF) algorithm \cite{liu2022polynomial}. Similarly, to address the contradiction caused by the fixed step-size in the MMC-SAF algorithm, the convex combination MMC-SAF (MMC-CSAF) algorithm \cite{zhao2023robust1} proposed by Zhao et al. achieves a faster convergence rate and lower steady-state error than the original MMC-SAF algorithm. Nevertheless, the MMC-CSAF algorithm requires simultaneous updates of two filters, which leads to a substantial increase in computational complexity.

Case 3) EIV and CR models

The MCC-SAF algorithm yields estimated error when the system input is disturbed  by noise. Subsequently, the bias-compensated MCC-SAF (BC-MCC-SAF) algorithm \cite{liu2021bias} mitigates this issue by introducing a biased compensated term. Additionally, since the CR NSAF (CR-NSAF) algorithm used to process signals with censored data also performs poorly when encountering input noise. Aiming at this problem, Wen et al. proposed the robust bias-compensated CR-NSAF (RBC-CRNSAF) algorithm \cite{wen2024robust}.

Fig. 6 presents the classification of ITL-based RSAF algorithms. Current developments in this field remain limited: variable-center MCC subband adaptive filtering algorithm has not been investigated, and studies on ITL-based nonlinear subband filtering algorithm are also inadequate.
\subsection{RSAF based on nonlinear losses}
Apart from the aforementioned sign subband algorithms and RSAF methods based on M-estimation and ITL, another widely adopted strategy is to develop RSAF algorithms with robustness against impulsive noise via the design of robust cost functions. In 2014, Sayin et al. adopted a logarithmic cost function for the design of robust adaptive filtering algorithms \cite{sayin2014novel}. This cost function is expressed as:
\begin{equation}
	\begin{split}
		\begin{array}{rcl}
			\begin{aligned}
				\label{029_1}			
				J(k)=T(k)-\frac{1}{\gamma}\text{ln}\big[1+\gamma T(k)\big],
			\end{aligned}
		\end{array}
	\end{split}
\end{equation}
where $T(k)$ is a function of the error signal. Motivated by the above idea, Yu et al. constructed a logarithmic cost function for the subband domain, i.e.,
\begin{equation}
	\begin{split}
		\begin{array}{rcl}
			\begin{aligned}
				\label{030_1}			
				J_{\text{LC}}(k)=\frac{1}{2\gamma}\sum_{i=0}^{N-1}\text{ln}\Big[1+\gamma\frac{e_{i,D}^2(k)}{\lvert\lvert \bm{u}_i(k)\lvert\lvert^2}\Big],
			\end{aligned}
		\end{array}
	\end{split}
\end{equation}
where $\gamma>0$ is a flexible parameter. Taking the gradient of $J_{\text{LC}}(k)$ with respect to $\bm{w}(k)$, the weight update rule of the logarithmic subband adaptive filter (LC-SAF) algorithm is \cite{yu2016two}
\begin{equation}
	\begin{split}
		\begin{array}{rcl}
			\begin{aligned}
				\label{030_2}			
				&\bm{w}(k+1)=\bm{w}(k)+\sum_{i=0}^{N-1}\frac{\mu\frac{\bm{u}_i(k)e_{i,D}(k)}{\lvert\lvert \bm{u}_i(k)\lvert\lvert_2^2}}{1+\gamma(e_{i,D}(k)/\lvert\lvert \bm{u}_i(k)\lvert\lvert)^2}.
			\end{aligned}
		\end{array}
	\end{split}
\end{equation}
Clearly, when impulsive noise occurs, term $\frac{1}{1+\gamma(e_{i,D}(k)/\lvert\lvert \bm{u}_i(k)\lvert\lvert)^2}$ in \eqref{030_2} approaches zero. This prevents erroneous gradients caused by outliers from participating in filter updates and thus achieves robustness against impulsive noise. In \cite{wen2016novel}, motivated by the normalized logarithmic cost function, Wen et al. developed the normalized logarithmic subband adaptive filter (NLSAF) algorithm, whose cost function is given by:
\begin{equation}
	\begin{split}
		\begin{array}{rcl}
			\begin{aligned}
				\label{032_1}			
				J_{\text{NL}}(k)=\frac{\lvert e_{i,D}(k)\lvert}{\sqrt{A(k)}}-\frac{1}{\gamma}\text{ln}\Big(1+\gamma\frac{\lvert e_{i,D}(k)\lvert}{\sqrt{A(k)}}\Big),
			\end{aligned}
		\end{array}
	\end{split}
\end{equation}
where $A(k)=\sum_{i=0}^{N-1}\bm{u}_i^{\text T}(k)\bm{u}_i(k)$. Based on the stochastic gradient descent method, the weight update rule of the NLSAF algorithm can be described as
\begin{equation}
\begin{split}
	\begin{array}{rcl}
		\begin{aligned}
			\label{032_2}			
			\bm{w}(k+1)=\bm{w}(k)+\mu\sum_{i=0}^{N-1}\frac{\gamma\bm{u}_i(k)e_{i,D}(k)}{A(k)+\gamma\sqrt{A(k)}\lvert e_{i,D}(k)\lvert}.
		\end{aligned}
	\end{array}
\end{split}
\end{equation}

In \cite{hur2016variable}, Hur et al. introduced the sum of squared subband normalized errors with respect to subband input vectors into the ln-type cost functions and proposed the step-size scaler normalized subband adaptive filtering (SSS-NSAF) algorithm, its cost function is defined by
\begin{equation}
	\begin{split}
		\begin{array}{rcl}
			\begin{aligned}
				\label{026}			
				J_{\text{SSS}}(k)=\frac{1}{2\gamma}\text{ln}\Big[1+\gamma\sum_{i=0}^{N-1}\frac{e_{i,D}^2(k)}{\lvert\lvert \bm{u}_i(k)\lvert\lvert^2}\Big].
			\end{aligned}
		\end{array}
	\end{split}
\end{equation}
The weight update rule is obtained by
\begin{equation}
	\begin{split}
		\begin{array}{rcl}
			\begin{aligned}
				\label{027}			
				\bm{w}(k+1)=\bm{w}(k)+\frac{\mu\sum_{i=0}^{N-1}\frac{\bm{u}_i(k)e_{i,D}(k)}{\lvert\lvert \bm{u}_i(k)\lvert\lvert^2}}{1+\gamma\sum_{i=0}^{N-1}\frac{e_{i,D}^2(k)}{\lvert\lvert \bm{u}_i(k)\lvert\lvert^2}}.
			\end{aligned}
		\end{array}
	\end{split}
\end{equation}
When impulsive noise appears, the step-size of the SSS-NSAF algorithm is attenuated to a very small value to suppress impulsive noise. Conversely, the value of $\frac{1}{1+\gamma\sum_{i=0}^{N-1}\frac{e_{i,D}^2(k)}{\lvert\lvert \bm{u}_i(k)\lvert\lvert^2}}$ approaches 1, and the SSS-NSAF algorithm degenerates into the NSAF algorithm. To further improve the performance of the SSS-NSAF algorithm in terms of convergence rate and steady-state error, Shen et al. proposed the sigmoid SSS-NSAF (S-SSS-NSAF) algorithm. This algorithm integrates the features of the sigmoid function and logarithmic cost function, i.e.,
\begin{equation}
	\begin{split}
		\begin{array}{rcl}
			\begin{aligned}
				\label{036_1}			
				J(k)=\frac{1}{1+\text{exp}(-\rho_1  J_{\text{SSS}(k)})},
			\end{aligned}
		\end{array}
	\end{split}
\end{equation}
where $\rho_1>0$ controls the sharpness of the sigmoid function.

Zayyani and Shi demonstrated that the continuous mixed $p$-norm (CMPN) adaptive filtering algorithm exhibits better robustness and estimation performance in the impulsive noise environment \cite{shi2018generalized,zayyani2014continuous}.  In 2021, Habibi et al. presented the generalized CMPN subband adaptive filtering (GCMPN-SAF) algorithm \cite{habibi2021robust}, and the cost function is detailed as
\begin{equation}
	\begin{split}
		\begin{array}{rcl}
			\begin{aligned}
				\label{037_1}			
				J(k)=\sum_{i=0}^{N-1}\int_1^2\frac{p[\theta(p-1.5)+1]\lvert e_{i,D}(k)\lvert^{p-1}}{\sqrt{\sum_{i=0}^{N-1}\bm{u}^{\text T}_i(k)\bm{u}_i(k)}}dp,
			\end{aligned}
		\end{array}
	\end{split}
\end{equation}
where $-2\leq\theta\leq2$ is a regulating factor, and the weight update rule is obtained as
\begin{equation}
	\begin{split}
		\begin{array}{rcl}
			\begin{aligned}
				\label{037_2}			
				\bm{w}(k+1)=&\bm{w}(k)+\frac{\mu\sum_{i=0}^{N-1}\tau_i(k)\bm{u}_i(k)\text{sgn}(e_{i,D}(k))}{\sqrt{\sum_{i=0}^{N-1}\bm{u}^{\text T}_i(k)\bm{u}_i(k)}},
			\end{aligned}
		\end{array}
	\end{split}
\end{equation}
where $\tau_i(k)$ represents the scale function of the $i$-th subband.

In \cite{liu2022sparsity}, the robust logarithmic hyperbolic cosine function NSAF (LHCNSAF) algorithm is proposed, which achieves superior performance under impulsive noise. Its cost function is formulated as:
\begin{equation}
	\begin{split}
		\begin{array}{rcl}
			\begin{aligned}
				\label{036}			
				J(k)=\frac{1}{\gamma}\sum_{i=0}^{N-1} \frac{1}{\lvert\lvert \bm{u}_i(k)\lvert\lvert^2}\text{lncosh}\big(\gamma e_{i,D}(k)\big).
			\end{aligned}
		\end{array}
	\end{split}
\end{equation}
By utilizing stochatic gradient descent method, the weight update rule of LHCNSAF algorithm can be obtained as
\begin{equation}
	\begin{split}
		\begin{array}{rcl}
			\begin{aligned}
				\label{037}			
				\bm{w}(k+1)=&\bm{w}(k)+\mu\sum_{i=0}^{N-1}\frac{\text{tanh}\big(\gamma e_{i,D}(k)\big)\bm{u}_i(k)}{\lvert\lvert \bm{u}_i(k)\lvert\lvert^2}.
			\end{aligned}
		\end{array}
	\end{split}
\end{equation}

In \cite{bahraini2024proposing}, Bahraini et al. proposed the RSAF algorithm based on the recursive least squares framework (SAF-RRLS) to deal with complex audio noise cancellation task. The algorithm adopts a cost function derived from the natural logarithm and hyperbolic cosine, which is defined as:
\begin{equation}
	\begin{split}
		\begin{array}{rcl}
			\begin{aligned}
				\label{041}			
				J(k)=&\sum_{i=0}^{N-1}\sum_{j=0}^k\phi_i^{k-j}\Big\{\frac{1}{p_1}\text{ln}\big[\text{cosh}(p_1e_{i,D}^2(j))\big]\Big\},
			\end{aligned}
		\end{array}
	\end{split}
\end{equation}
where $0<\phi\leq 1$ is the forgetting factor and $p_1>0$ is a constant. The corresponding weight update rule is given by
\begin{equation}
	\begin{split}
		\begin{array}{rcl}
			\begin{aligned}
				\label{042}			
				&\bm{w}(k+1)=\bm{w}(k)+\mu\sum_{i=0}^{N-1}h(e_{i,D}(k))\textbf{P}_{i,D}^{-1}(k)e_{i,D}(k)\bm{u}_i(k),
			\end{aligned}
		\end{array}
	\end{split}
\end{equation}
where
\begin{equation}
	\begin{split}
		\begin{array}{rcl}
			\begin{aligned}
				\label{043}					
				h(e_{i,D}(k))=\frac{\text{tanh}(p_1e_{i,D}(k))}{e_{i,D}(k)},
			\end{aligned}
		\end{array}
	\end{split}
\end{equation}
\begin{equation}
	\begin{split}
		\begin{array}{rcl}
			\begin{aligned}
				\label{044}			
				&\textbf{P}_{i,D}^{-1}(k)=\phi_i^{-1}\Big\{\textbf{P}_{i,D}^{-1}(k-1)-\frac{\phi_i^{-1}h(e_{i,D}(k))\textbf{P}_{i,D}^{-1}(k-1)\bm{u}_i^{\text T}(k)\bm{u}_i(K)\textbf{P}_{i,D}^{-1}(k-1)}{1+\phi_i^{-1}h(e_{i,D}(k))\textbf{P}_{i,D}^{-1}(k-1)\bm{u}_i^{\text T}(k)\bm{u}_i(k)}\Big\}.
			\end{aligned}
		\end{array}
	\end{split}
\end{equation}

As mentioned earlier, the SSAF algorithm relies solely on the phase information of subband error signals to update the adaptive filter, which leads to a slow convergence rate. To fully exploit both amplitude and phase information of subband error signals, Ye et al. proposed the normalized subband p-norm (NSPN) algorithm based on the mean p-power error criterion. The cost function of the NSPN algorithm is formulated as: \cite{ye2023p}
\begin{equation}
	\begin{split}
		\begin{array}{rcl}
			\begin{aligned}
				\label{045}			
				J(k)=&\sum_{i=0}^{N-1}\lvert e_{i,D}(k)\lvert^p,
			\end{aligned}
		\end{array}
	\end{split}
\end{equation}
where the parameter $1<p<\alpha$, and $\alpha$ denotes the characteristic index of the $\alpha$-stable noise. Then, the weight update rule of the NSPN algorithm can be described as
\begin{equation}
	\begin{split}
		\begin{array}{rcl}
			\begin{aligned}
				\label{047_a}			
				&\bm{w}(k+1)=\bm{w}(k)+\mu\sum_{i=0}^{N-1}\frac{\lvert e_{i,D}(k)\lvert^{p-2}e_{i,D}(k)\bm{u}_i(k)}{\lvert\lvert \bm{u}_i(k)\lvert\lvert_p^p}.
			\end{aligned}
		\end{array}
	\end{split}
\end{equation}
Note that, the NSPN algorithm will degenerate into the NSAF algorithm when $p=2$. In addition, the authors also developed a novel SSAF (NSSAF) algorithm by setting $p=1$, the weight vector update of the NSSAF algorithm is 
\begin{equation}
	\begin{split}
		\begin{array}{rcl}
			\begin{aligned}
				\label{047_b}			
				&\bm{w}(k+1)=\bm{w}(k)+\mu\sum_{i=0}^{N-1}\frac{\text{sgn}\{e_{i,D}(k)\}\bm{u}_i(k)}{\lvert\lvert \bm{u}_i(k)\lvert\lvert_1}.
			\end{aligned}
		\end{array}
	\end{split}
\end{equation}
Furthermore, to address the issues of fixed $p$ parameter, the authors proposed the variable $p$-norm NSPN (VP-NSPN) algorithm. However, when the input signal is corrupted by impulsive noise, outliers are introduced into the update process of the NSPN algorithm through the subband input signals, which leads to unstable convergence or even divergence. To address this issue, Ye et al. proposed the fractional-order NSPN (FoNSPN) algorithm based on fractional-order stochastic gradient descent in \cite{ye2025p}. The FoNSPN algorithm exhibits robustness against both impulsive noise and impulsive inputs, and achieves a faster convergence rate than the original NSPN algorithm.

In \cite{devi2025robust}, the authors proposed the  fractional-order von Mises subband adaptive filtering (FoVMSAF) algorithm to suppress impulsive noise in adaptive feedback cancellation systems for hearing aids. In \cite{gong2025subband}, inspired by the concept of normalization, Gong et al. proposed the square sine NSAF (SS-NSAF) algorithm to combat impulsive noise. The cost function of the SS-NSAF algorithm is given by
\begin{equation}
	\begin{split}
		\begin{array}{rcl}
			\begin{aligned}
				\label{046}			
				J(k)=&\sum_{i=0}^{N-1}c\text{sin}^2\Big[\text{min}\Big(\frac{\lvert e_{i,\text{ss}}(k)\lvert}{2},\frac{\pi}{2}\Big)\Big],
			\end{aligned}
		\end{array}
	\end{split}
\end{equation}
where $c$ denotes the threshold parameter, $e_{i,\text{ss}}(k)=\frac{e_{i,D}(k)}{c\lvert\lvert \bm{u}_i(k)\lvert\lvert}$ is the normalization error, and the weight update formula of SS-NSAF algorithm is
\begin{equation}
	\begin{split}
		\begin{array}{rcl}
			\begin{aligned}
				\label{047}			
				&\bm{w}(k+1)=\bm{w}(k)+\mu\sum_{i=0}^{N-1}\text{sin}\Big\{\Phi\big[\frac{e_{i,\text{ss}}(k)}{2}\big]e_{i,\text{ss}}(k)\Big\}\bm{u}_{i,\text{ss}}(k),
			\end{aligned}
		\end{array}
	\end{split}
\end{equation}
where $\bm{u}_{i,\text{ss}}(k)=\bm{u}_i(k)/\lvert\lvert \bm{u}_i(k)\lvert\lvert$ denotes normalization subband input vector, and
\begin{equation}
	\label{047_1}
	\Phi\big[\frac{e_{i,\text{ss}}(k)}{2}\big]=
	\left\{ \begin{aligned}
		&-\pi/2  \;\;\;\;\;\;\;\;\;e_{i,\text{ss}}(k)<-\pi\\ 
		&e_{i,\text{ss}}(k)/2  \;\;\;\;\;\lvert e_{i,ss}(k)\lvert<\pi\\
		&\;\;\pi/2 \;\;\;\;\;\;\;\;\;\;\;\;e_{i,ss}(k)\geq\pi.
	\end{aligned} \right.
\end{equation}

To provide a clearer structure for this paper, we summarize the algorithms from the following four aspects: 1) EIV model; 2) VSS strategies; 3) sparse system identification; 4) nonlinear tasks.

Case 1) EIV model

In \cite{zhao2023robust}, Zhao and Cao proposed the robust logarithmic total least squares NSAF (RNSAF-LTLS) algorithm to address both noisy inputs and impulsive noise. Its cost function is formulated as:
 \begin{equation}
 	\begin{split}
 		\begin{array}{rcl}
 			\begin{aligned}
 				\label{040}			
 				J(k)=&\sum_{i=0}^{N-1}\frac{1}{2\gamma}\text{log}\Big[1+\gamma\frac{e_{i,D}^2(k)}{\lvert\lvert \widetilde{\bm w}(k)\lvert\lvert^2\lvert\lvert\widetilde{\bm{u}}_i(k)\lvert\lvert^2}\Big],
 			\end{aligned}
 		\end{array}
 	\end{split}
 \end{equation}
 where $\widetilde{\bm{w}}(k)=[\bm{w}^{\text T}(k),-\sqrt{\theta_i}]^{\text T}$, and $\widetilde{\bm u}_i(k)=\bm{u}_i(k)+\bm{x}_i(k)$, where $\bm{x}_i(k)$ denotes the subband input noise vector with variance $\sigma_{x_i}^2$, and $\theta_i=\sigma_{v_i}^2/\sigma_{x_i}^2$, where $\sigma_{v_i}^2$ denotes the variance of the subband noise signal $v_i(k)$.
 
 Case 2) Sparse system identification
 \begin{figure}[htb]
 	\centering
 	\includegraphics[scale=1.1] {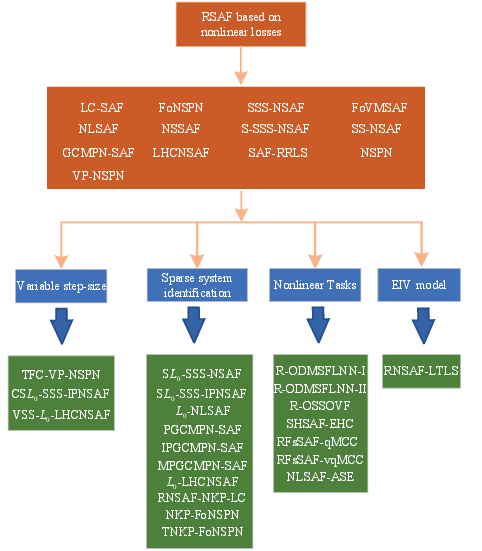}
 	\vspace{-1em} \caption{Classiﬁcation of RSAF based on nonlinear losses.}
 	\label{Fig6}
 \end{figure} 
 
The S-SSS-NSAF algorithm suffers from slow convergence and poor steady-state performance for sparse systems. To address this problem, Shen et al. added an additional $L_0$-norm constraint term on filter coefficients to \eqref{036_1} and proposed the S$L_0$-SSS-NSAF algorithm \cite{shen2021robust}, which achieves a lower steady-state error than the S-SSS-NSAF algorithm. To further improve the convergence rate of the S$L_0$-SSS-NSAF algorithm, the authors proposed the S$L_0$-SSS-IPNSAF algorithm based on the improved proportional strategy. In \cite{shen20180}, the $L_0$-norm constraint NLSAF ($L_0$-NLSAF) algorithm achieves a lower steady-state error than the NLSAF algorithm under sparse system identification scenarios. The cost function of the $L_0$-NLSAF algorithm is 
\begin{equation}
	\begin{split}
		\begin{array}{rcl}
			\begin{aligned}
				\label{029}			
				J(k)=\sum_{i=0}^{N-1}\Bigg[\frac{\lvert e_{i,D}(k)\lvert}{\sqrt{\bm{U}(k)}}-\frac{1}{\gamma}\text{ln}\Big(1+\gamma\frac{\lvert e_{i,D}(k)\lvert}{\sqrt{\bm{U}(k)}}\Big)\Bigg]+\chi\lvert\lvert \bm{w}(k)\lvert\lvert_0,
			\end{aligned}
		\end{array}
	\end{split}
\end{equation}
where $\lvert\lvert \cdot\lvert\lvert_0$ represents the $L_0$-norm constraint, and $\chi$ denotes the penalty factor. 

Later, to improve the convergence performance of the GCMPN-SAF algorithm in sparse system identification, the authors proposed three proportionate GCMPN-SAF algorithms \cite{habibi2021robust}, namely the PGCMPN-SAF, IPGCMPN-SAF, and MPGCMPN-SAF algorithms. The $L_0$-norm GCMPN-SAF ($L_0$-GCMPN-SAF) algorithm was also proposed to reduce the steady-state misadjustment of the GCMPN-SAF algorithm. Furthermore, aiming at the block-sparse system identification problem, the block-sparse GCMPN-SAF (BS-GCMPN-SAF) algorithm was also developed. In \cite{liu2022sparsity}, the authors developed the $L_0$-norm LHCNSAF ($L_0$-LHCNSAF) algorithm to further reduce the steady-state error of the LHCNSAF algorithm. 

Recently, Ye and Zhao adopted the NKP decomposition technique to decompose the sparse system into two shorter subsystems. Combined with the logarithmic cost function, the authors proposed the RNSAF-NKP-LC algorithm \cite{ye2025nearest} achieves a faster convergence rate than the LC-SAF algorithm under sparse systems. In 2026, the NKP-based FoNSPN (NKP-FoNSPN) algorithm \cite{ye2026fractional} proposed by Ye et al. leverages the advantages of the NKP decomposition technique in sparse system identification, and thus achieves a faster convergence rate than the FoNSPN algorithm. In addition, the authors also proposed a novel transformed NKP (TNKP) decomposition technique. The resulting TNKP-FoNSPN algorithm achieves further improved steady-state performance compared with the NKP-FoNSPN algorithm. For active noise control scenarios, the filterd-x TNKP-FoNSPN (TNKP-FxFoNSPN) algorithm realizes reliable control over noise signals \cite{ye2026fractional}.

Case 3) VSS strategies

The VP-NSPN algorithm adopts a fixed step-size, so it cannot achieve both fast convergence rate and low steady-state error. In \cite{ye2023p}, the authors proposed tap-weights feedback-based convex combination VP-NSPN (TFC-VP-NSPN) algorithm effectively addresses this issue. Nevertheless, the high computational complexity introduced by the TFC technique remains an unsolved problem. To address the problem of fixed step-size in the S$L_0$-SSS-IPNSAF algorithm, a convex combination version was developed, namely the CS$L_0$-SSS-IPNSAF algorithm \cite{shen2021robust}. Additionally, a variable step-size $L_0$-LHCNSAF (VSS-$L_0$-LHCNSAF) algorithm is proposed to achieve a faster convergence rate and lower steady-state misadjustment than the $L_0$-LHCNSAF algorithm \cite{liu2022sparsity}.

Case 4) Nonlinear tasks

In this subsection, all aforementioned algorithms are limited to linear systems and perform poorly for nonlinear systems. For nonlinear system identification, functional link neural networks (FLNNs), spline filtering, Volterra filtering, and kernel filtering are the prevailing methods to develop adaptive filters with nonlinear processing capabilities. In \cite{ye2024optimal}, the authors proposed the robust optimal delayless multi-sampled multiband structured subband FLNN (R-ODMSFLNN-I) algorithm based on the M-estimate strategy. This algorithm achieves stable convergence under impulsive noise and delivers a notably faster convergence rate than the DMSFLNN algorithm in nonlinear system identification. Furthermore, based on the energy constraint of the weight update increment, the authors further proposed the R-ODMSFLNN-II algorithm \cite{ye2024optimal}. To cope with the complex nonlinear active noise control scenarios, the robust optimal SSOVF (R-OSSOVF) algorithm based on the weight energy constraint was presented to eliminate unnecessary noise \cite{ye2024optimal}.
In \cite{yu2024performance}, the subband Hammerstein spline adaptive filtering algorithm with the exponential hyperbolic cosine (SHSAF-EHC) was presented to combat impulsive noise, which established by minimizing the following cost function, i.e.,
\begin{equation}
	\begin{split}
		\begin{array}{rcl}
			\begin{aligned}
				\label{011}			
				J(e(k))=1-e^{-\text{cosh}^2(e(k))}.
			\end{aligned}
		\end{array}
	\end{split}
\end{equation}

 In addition, Yin et al. presented the robust filtered-s SAF algorithm based on the $q$-gradient maximum correntropy criterion (RFsSAF-qMCC) \cite{yin2021robust}. This algorithm achieves strong suppression of impulsive noise for nonlinear active noise control, yet it comes with higher computational complexity. However, the fixed $q$-gradient in the RFsSAF-qMCC algorithm leads to the inability to simultaneously achieve a lower steady-state error and a faster convergence rate. To address this issue, the author further developed its variable q-gradient variant, namely the RFsSAF-vqMCC algorithm \cite{yin2021robust}. Furthermore, Yang et al. developed a novel nonlinear SAF algorithm based on the Andrew’s sine estimator (NLSAF-ASE) to deal with the complex nonlinear Van der Pol–Duffing oscillator (VDPDO) system \cite{yang2024nonlinear}, where the function of the robust ASE is given by
\begin{equation}
	\label{014}
	J(e(k))=
	\left\{ \begin{aligned}
		&4\text{sin}^2(\frac{e(k)}{c}) \text{ if } \lvert e(k)\lvert\leq\pi c\\ 
		&\;\;\;\;\;\;\;\;4 \;\;\;\;\;\;\;\;\;\;\;\;\;\text{otherwise},
	\end{aligned} \right.
\end{equation}
where $c>0$ is a threshold parameter and the corresponding update rule are given by
\begin{equation}
	\label{015}
	\Theta(e(k))=
	\left\{ \begin{aligned}
		&\frac{2}{c}\text{sin}(\frac{e(k)}{c}) \text{ if } \lvert e(k)\lvert\leq\pi c\\ 
		&\;\;\;\;\;\;\;\;0 \;\;\;\;\;\;\;\;\;\;\;\;\;\text{otherwise},
	\end{aligned} \right.
\end{equation}
\begin{equation}
	\begin{split}
		\begin{array}{rcl}
			\begin{aligned}
				\label{016}			
				\bm{w}(k+1)=\bm{w}(k)+\mu\sum_{i=0}^{N-1}\frac{\bm{u}_i(k)}{\lvert\lvert \bm{u}_i(k)\lvert\lvert_2^2}\Theta(e_{i,D}(k)).
			\end{aligned}
		\end{array}
	\end{split}
\end{equation}
Clearly, when impulsive noise occurs, the value of $\lvert e(k)\lvert$ is large, so $\Theta(e(k))$ becomes 0. The adaptive filter $\bm{w}(k)$ stops iterating to achieve robustness against impulsive noise. Obviously, the selection of the hyperparameter $c$ directly affects the performance of the NLSAF-ASE algorithm, which is a problem that needs to be addressed. 

Fig. 7 presents the classification of nonlinear losses-based RSAF algorithms.
\begin{figure}[htb]
	\centering
	\includegraphics[scale=0.6] {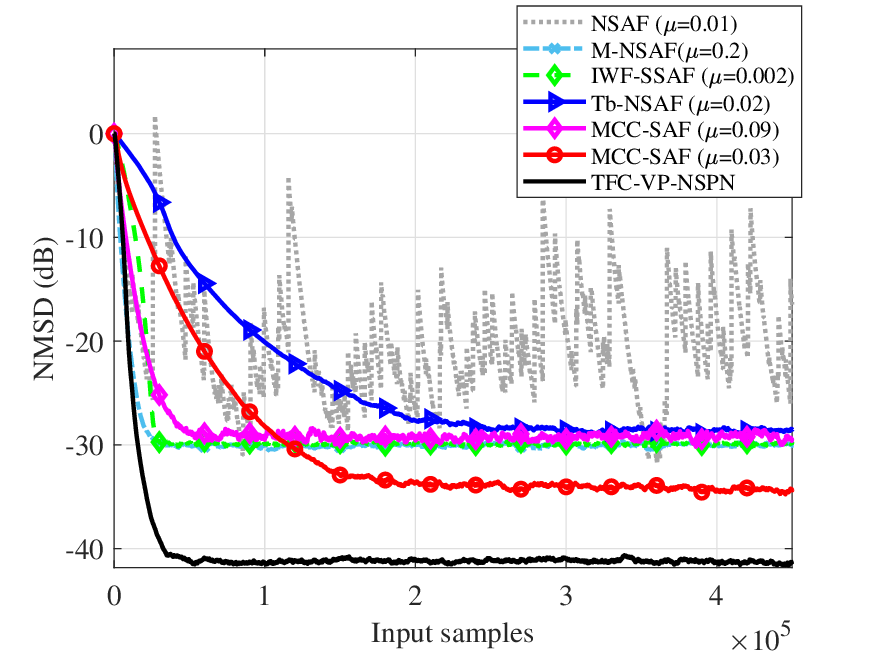}
	\vspace{-1em} \caption{NMSDs of the algorithms under $\alpha$-stable noise with $\alpha=1.2$.}
	\label{Fig0}
\end{figure} 

In Fig. 8, the unknown system $\bm{w}_0$ is consistent with that in Fig. 9 of \cite{ye2024p}. The length of
the adaptive filter is set to 512. Clearly, the MCC-SAF algorithm converges faster than the Tb-NSAF algorithm but slower than the M-NSAF algorithm. The slower convergence of the IWF-SSAF algorithm relative to the M-NSAF algorithm arises because the former only exploits the phase information of subband error signals to update filter weights, while the amplitude information cannot be utilized. Compared with other algorithms, the TFC-VP-NSPN algorithm based on the convex combination strategy achieves superior steady-state performance over all counterparts, yet it incurs the highest computational complexity.

\begin{figure}[htb]
	\centering
	\includegraphics[scale=1.4] {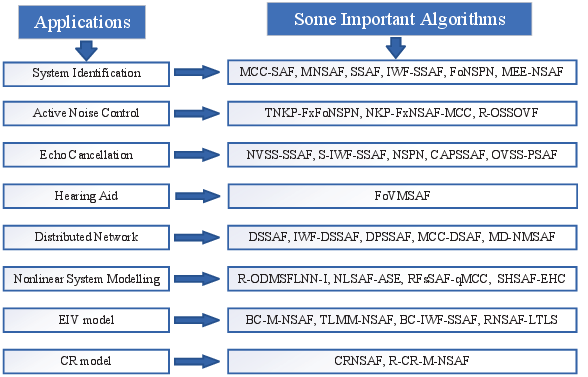}
	\vspace{-1em} \caption{ Some important RSAF algorithms and their applications.}
	\label{Fig7}
\end{figure}

\subsection{RSAF based on adaptive networks}
Adaptive networks have been widely used in the past decade in applications such as spectrum sensing \cite{moghimi2011adaptive}, target localization and tracking \cite{pak2016distributed}, biological behavior modeling \cite{treur2020network}, active noise control \cite{li2023distributed}, and beamforming \cite{zhao2012beam}. Distributed adaptive algorithms are crucial for optimization, inference, and estimation problems within networks. In some applications, nodes are not only interfered with by impulsive noise, but also the input signals may exhibit high correlation; therefore, considering both scenarios, the SSAF algorithm was initially introduced into distributed networks and the diffusion SSAF (DSSAF) algorithm was proposed \cite{ni2015diffusion}. For the purpose of estimating network target parameters with sparsity, the proportionality strategy-based DSSAF (DPSSAF) and its $L_0$-norm enhanced version have been proposed to further improve the convergence speed and estimation accuracy of the DSSAF algorithm \cite{shi2017two}. In \cite{wang2017diffusion}, the authors generalized IWF-DSSAF for distributed estimation and proposed the IWF-DSSAF algorithm, which outperforms the DSSAF algorithm in terms of convergence speed and tracking ability. In addition, the stability analysis of the IWF-DSSAF algorithm was also carried out based on Price's theorem. In order to obtain faster convergence speed in sparse distributed system identification, the IWF-IPDSSAF algorithm was also introduced by incorporating an improved proportionate matrix.  
\begin{table*}[htp]
	\renewcommand\arraystretch{0.9}
	\setlength{\abovecaptionskip}{0cm}
	\setlength{\belowcaptionskip}{0cm}
	\begin{center}
		\caption{Comparison of the computational complexity of several important RSAF algorithms}
		\begin{tabular}{c c c c c c c c} 
			\hline
			Algorithms &  +/- & $\times$/$\div$  & Comparator & $\text{Sign}(\cdot)$ & $|\cdot|$ & $\text{exp}(\cdot)$& $\text{Re}(\cdot)$\\            
			\hline
			IWF-SSAF \cite{yu2016novel}&$3LN$ & $(3L+3)N$&-&$N$&-&-&-\\
			M-NSAF \cite{yu2019m} &$3LN$ & $(3L+3)N$&$N$&-&$N$&-&-\\
			MCC-SAF \cite{yu2016two} &$4LN-2$ & $(4L+7)N$&-&-&-&$N$&-\\
			MEE-SAF \cite{lu2016new} &$(4L-1)NM$ & $(4L+2)MN$&-&-&-&$MN$&-\\
			FoNSPN \cite{ye2025p}&$(2L+4)N$ & $(3L+3)N$&-&$N$&$N$&-&$NL$\\
			LC-SAF \cite{yu2016two} &$(4L-1)N$ & $(4L+7)N$&-&-&-&-&-\\
			MEE-IPSAF \cite{lu2016new} &$(4L-1)NM$ & $(5L+2)MN+2NL$&-&-&-&$MN$&-\\
			\hline
		\end{tabular}
	\end{center}
\end{table*}

To utilize the MCC-SAF algorithm for distributed estimation in the presence of impulsive interference, a diffusion based MCC-SAF (MCC-DSAF) algorithm was developed \cite{guo2019diffusion}. Further introducing an improved proportionate matrix, the MCC-IPDSAF algorithm was also developed, which can better identify the sparse system. Recently, the M-NSAF algorithm has been used for distributed estimation of multi-task networks in impulsive noise and the multi-task diffusion normalized M-estimate subband adaptive filtering (MD-NMSAF) algorithm was proposed \cite{xu2023robust}, its stability and MSD performance were analyzed and validated by computer simulation. Fig. 9 illustrates some important RSAF algorithms and their applications.

Broadly speaking, existing subband adaptive filtering methods for handling non-Gaussian noise (mainly impulsive noise) fall mainly into two categories: (1) robust cost functions and (2) M-estimation and other censoring-based algorithms. The former replaces the traditional mean square error (MSE) criterion with a more robust cost function, which is less sensitive to large-amplitude impulsive noise and can effectively mitigate its interference. The core idea of the latter is to preprocess the error signal contaminated by impulsive noise by censoring excessively large outliers. The advantage of the former is that it utilizes all error samples, ensuring data integrity. However, it often incurs higher computational complexity and may suffer from a slower initial convergence rate, especially with high-order filters. The latter offers lower computational complexity but may discard some data points through clipping. Furthermore, as illustrated in Figs. 3, 5, 6, and 7, we categorize various RSAF algorithms into five groups according to their target tasks: variable step-size, sparse system identification, EIV model, CR model, and nonlinear model. Unfortunately, most existing RSAF algorithms are only capable of handling a single task and cannot cope with multi‑task scenarios simultaneously.
\begin{figure}[htp]
	\centering  
	\includegraphics[scale=0.5] {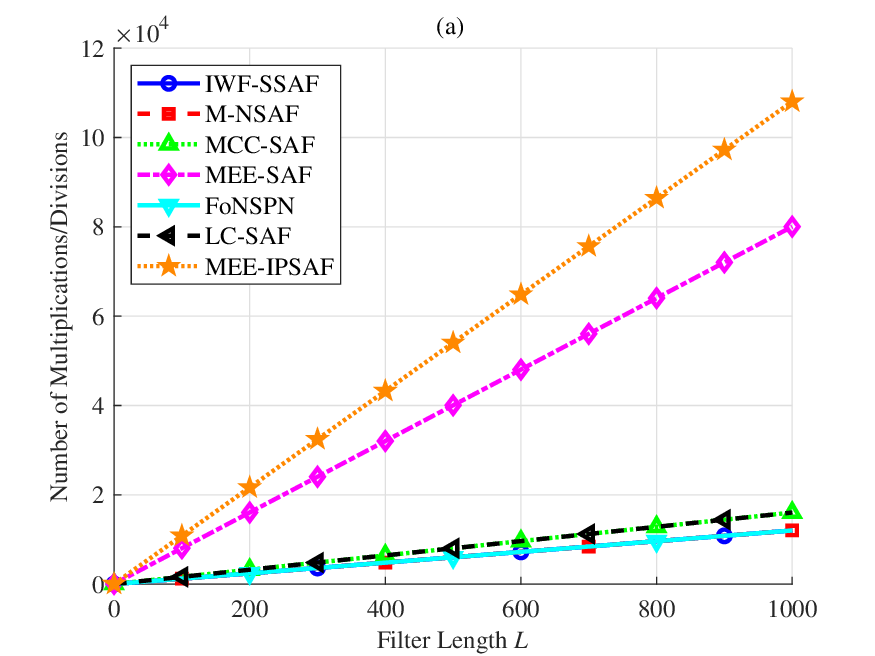}  
	\hspace{0.1ex}									 
	\includegraphics[scale=0.5] {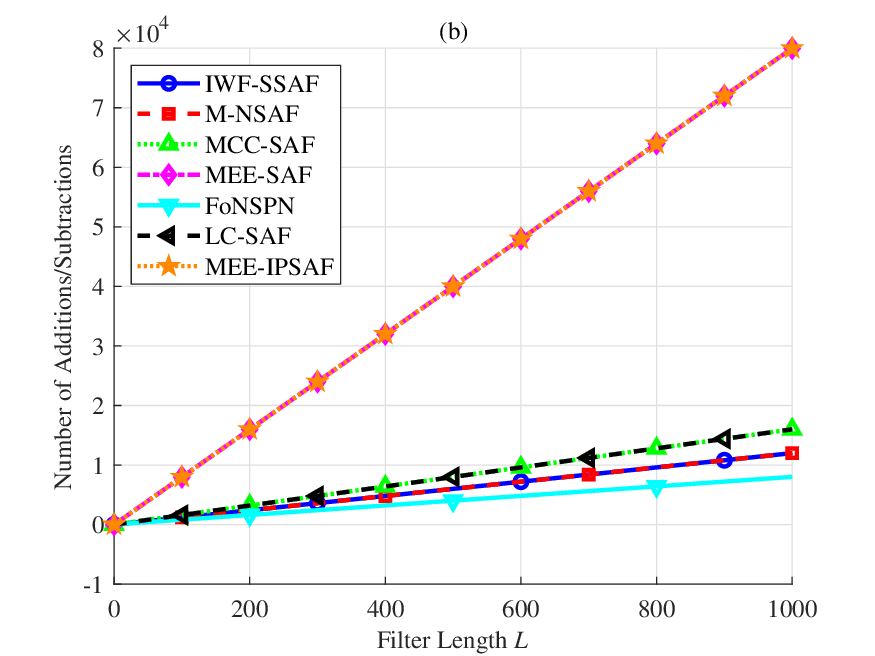}
	\caption{The computational complexity of several important RSAF algorithms. (a) The computational complexity of multiplications and divisions versus the parameter $L$; (b) The computational complexity of additions and subtractions versus the parameter $L$. [$N=4$, $M=5$]. }
	\label{Fig12}
\end{figure}

 In Table 2, we compare the computational complexity of several important RSAF algorithms. It is worth noting that the computational cost incurred by decomposing the input and error signals into subband domains is not taken into account. As shown in Fig. 10(a), the multiplication computational cost of the MCC-SAF and LC-SAF algorithms is slightly higher than that of the IWF-SSAF, M-NSAF and FoNSPN algorithms. In contrast, the multiplication computational complexity of the MEE-SAF algorithm increases remarkably due to its reliance on historical data. Furthermore, the MEE-IPSAF algorithm introduces a proportional matrix to accelerate convergence in sparse systems, which results in a higher computational complexity compared with the MEE-SAF algorithm. Fig. 10(b) further presents the addition computational cost of all algorithms, yielding conclusions similar to those from Fig. 10(a).

So far, we have classified existing RSAF algorithms from five aspects: low-order statistics, M-estimation, ITL, nonlinear loss functions, and distributed networks. It is evident that parameter selection plays a critical role in the performance of these algorithms. In the following, we discuss in detail the selection criteria and optimization strategies for the step-size \(\mu\), kernel width \(\sigma\), $p$-norm order, and M-estimation thresholds. For the fxied step-size $\mu$, a large step-size enables RSAF algorithms to achieve a faster convergence rate at the cost of higher steady-state error. By contrast, a small step-size yields lower steady-state error but slows down the convergence rate. Existing methods to address the drawbacks of fixed step sizes mainly adopt VSS \cite{zheng2017robust, paleologu2008variable, ni2009variable, shin2012normalised, jeong2012variable, yu2016new,xia2016shrinkage, yu2016band,xu2023robust}, CSS \cite{shen2017normalized, feng2024multi}, CC \cite{peng2022combined}, and switched step-size (SSS) \cite{li2026transform, li2026switched,luo2025widely,huang2022general,guo2022normalized} strategies. The core idea of these strategies is to adopt a large step-size during the transient phase for rapid convergence, and employ a small step-size in the steady-state phase to maintain low steady-state error. The kernel width $\sigma$ shares similar characteristics with the step-size, which governs the convergence rate and steady-state error of the algorithm. To tackle the limitations of fixed kernel width, numerous variable kernel width (VKW) \cite{huang2017adaptive,shi2018improved,zhou2020statistics,zhao2021variable,wang2020variable,wang2015adaptive} strategies have been proposed in existing research. For the $p$-norm order, the value of $p$ is generally set to $p=\alpha-0.05$ under $\alpha$-stable noise. Although the characteristic exponent $\alpha$ is usually unknown in practical applications, we suggest estimating $\alpha$ via the error signal to develop the variable $p$-norm strategy \cite{ye2023p,nikias1995signal,ba2009information,zhij2011adaptive,krupinski2006approximated}. For the M-estimation, the threshold parameter \(\epsilon\) governs the robustness of the algorithm against impulsive noise. In general, a smaller \(\epsilon\) improves the robustness, and its adaptive updating schemes can be found in \cite{xu2022modified,9933850}. For the number of subbands $N$, a large $N$ provides stronger decorrelation for correlated input signals and therefore accelerates the convergence rate of the RSAF algorithm. Inevitably, once $N$ exceeds a certain threshold, no further improvement in convergence can be obtained.
\section{ Discussion and Future Perspectives}
Over the past decade, the family of robust subband adaptive filtering (RSAF) algorithms has expanded considerably, with numerous variants designed to handle impulsive noise in correlated input scenarios. Despite these advances, a critical examination of the literature reveals that many proposed methods rest on restrictive assumptions, involve sensitive hyperparameters, and lack comprehensive theoretical guarantees. In this section, we first provide a deeper critical discussion of the main categories of RSAF algorithms, highlighting their intrinsic trade‑offs and unresolved issues. We then summarize the overarching limitations that persist across these approaches, and finally outline promising directions for future research.
\subsection{Discussion of existing RSAF families}
1) Low‑order statistics‑based algorithms 

These methods replace the squared‑error loss with low‑order error metrics, which can effectively suppress large anomalous outliers. Nevertheless, they discard amplitude information entirely, leading to slow convergence even in the absence of impulsive noise. This inherent trade‑off, where robustness is obtained at the expense of convergence speed, is frequently overlooked in performance comparisons that focus solely on impulsive‑noise scenarios.
 Moreover, the variable step‑size and regularization strategies proposed for SSAF rely heavily on heuristic rules (e.g., minimizing an upper bound of MSD) that may not be globally optimal, and their performance degrades noticeably when the noise distribution deviates from the assumed symmetric $\alpha$‑stable model.
 
 2) M‑estimation‑based algorithms
 
 These algorithms offer a more balanced solution by using thresholding (Huber, Hampel, Tukey) to down‑weight outliers while preserving error amplitude for small‑magnitude samples. Nevertheless, their performance is critically dependent on the threshold parameter $\epsilon$, which is typically set empirically or updated via simplistic rules (e.g., Equation (17)) that lack rigorous adaptation to time‑varying noise statistics. In addition, when the impulsive noise is not strictly sparse but exhibits heavy‑tailed continuous distributions, the hard/soft cut‑off functions often become inefficient, causing either insufficient suppression or unnecessary attenuation of valid samples. The recent efforts to combine M‑estimation with proportionate or bias‑compensation strategies further increase algorithmic complexity without a unified theoretical framework for joint optimization.
 
 3) ITL‑based algorithms
 
 The correntropy and minimum error entropy criteria provide a theoretically elegant way to achieve robustness via kernel‑based nonlinear weighting. However, the kernel bandwidth $\sigma$ plays a role analogous to the step‑size, and its optimal value depends on both the noise distribution and the signal‑to‑noise ratio. Moreover, the computational cost of ITL methods is substantially higher than that of sign‑based or M‑estimator approaches, especially when historical data (MEE) or affine projections (MCC‑APSAF) are involved. This makes them impractical for real‑time low‑power devices, despite their superior steady‑state performance in simulations.
 
 4) Nonlinear loss function‑based algorithms
 
 These methods design bespoke cost functions (logarithmic, sigmoid, mixed‑norm, hyperbolic cosine) to limit the influence of large errors. While they offer greater flexibility, they introduce additional hyperparameters whose physical meanings and optimal ranges are seldom clarified. The selection of these parameters is often problem‑specific, and no systematic guideline exists for their tuning across different applications. Furthermore, their robustness properties are usually demonstrated empirically, with limited theoretical analysis on how the shape of the loss function affects the convergence dynamics under various impulsive noise models.
 \subsection{Future research directions}
 With these limitations in mind, we propose the following avenues for future investigation:
 
 1) Integration of deep learning with RSAF
 
 Neural networks can be employed to learn optimal parameters (e.g., the M‑estimation threshold, kernel width, or step‑size) in an end‑to‑end manner, adapting to changing noise environments without manual tuning. This synergy could significantly enhance the generalization capability of RSAF algorithms.
 
 2) Low‑complexity RSAF designs for VLSI implementation
 
 There is a pressing need to develop simplified RSAF architectures that maintain robust performance while reducing arithmetic operations and memory footprint. Approximate computing, fixed‑point arithmetic, and hardware‑aware algorithm co‑design are promising directions to enable real‑time processing on wearable and portable devices.
 
 3) RSAF for strong interference and dynamic channels
 
Distributed RSAF networks tailored for underwater acoustic sensor arrays or mobile networks should be investigated, with emphasis on robustness to channel variations, node failures, and impulsive noise from biological or geological sources.

4) Deep unrolling and meta‑learning for RSAF

Instead of manually crafting hyperparameter update rules, one can unroll iterative RSAF updates into a deep network and train it end‑to‑end, or use meta‑learning to quickly adapt to new noise conditions with few gradient steps. Such approaches may alleviate the parameter‑tuning burden and improve adaptability in practical engineering scenarios.

\section{Conclusions}

This paper presents a systematic survey of state-of-the-art robust subband adaptive filter (RSAF) algorithms. Existing RSAF methods are categorized into five major families: M-estimation-based, low-order statistics-based, information-theoretic learning (ITL), nonlinear loss function-based, and adaptive network-based algorithms. To improve the structural clarity of the paper, each family is further divided into subcategories according to its core function. We also analyze the computational complexity and application scenarios of representative RSAF algorithms, and summarize key rules for hyperparameter selection and tuning.
%

\end{document}